\RequirePackage{fix-cm}
\documentclass[twocolumn]{svjour3}          
\makeatletter
\def\makeheadbox{}
\makeatother
\smartqed  
\usepackage{graphicx}
\usepackage{amsmath}
\usepackage{amssymb}
\usepackage{widetext}
\usepackage{hyperref}
\journalname{}
\begin{document}


\title{Dependence of the band gap in CuO monolayer on Coulomb interactions and magnitude of the hopping integrals}


\author{Ilya Makarov         \and
Igor Nekrasov \and
Maxim Korshunov 
}


\institute{I.~A.~Makarov \at
              Kirensky Institute of Physics, Federal Research Center KSC SB RAS, Krasnoyarsk, Russia\\
              \email{maki@iph.krasn.ru}           
\and
I.~A.~Nekrasov \at
              Institute of Electrophysics of the Ural Branch of the Russian Academy of Sciences, Ekaterinburg, Russia\\
              P.N. Lebedev Physical Institute of the Russian Academy of Sciences, Moscow, Russia\\
              \email{nekrasov@iep.uran.ru}           
           \and
M.~M.~Korshunov \at
              Kirensky Institute of Physics, Federal Research Center KSC SB RAS, Krasnoyarsk, Russia\\
              \email{mkor@iph.krasn.ru}
              }

\date{Received: date / Accepted: date}

\maketitle

\begin{abstract}
The band structure, orbital contributions to the spectral weight of the states at the top of the valence band, and the type of band gap in a CuO monolayer are investigated for different values of the hopping integrals and the Coulomb interactions on copper, $U'_d$, and oxygen, $U'_p$. The electronic structure of quasiparticle excitations is calculated using an eight-band $p$–$d$ model that includes all Cu $3d$ and O $2p$ orbitals, together with the generalized tight-binding method and the the equations of motion method for Green’s functions of Hubbard operators within the multiband Hubbard model. The energy spectrum of local states and dispersionless quasiparticle excitations is obtained. The ratio ${{{U'_d}} \mathord{\left/
 {\vphantom {{{U'_d}} {{U'_p}}}} \right.
 \kern-\nulldelimiterspace} {{U'_p}}}$ determines both the magnitude and the type of the band gap. Depending on this ratio, Mott–Hubbard (MH), charge-transfer (CT), or interorbital band gap can arise. When $U'_d$ dominates over $U'_p$, the system is insulating, with a band gap opening between $d$-orbitals. A metallic state can be realized only when $U'_p$ exceeds $U'_d$. The metal–insulator transition driven by increasing hopping integrals is possible only for $U'_d < 1.5U'_p$.

\PACS{74.25.Jb \and 74.72.-h \and 61.50.Ks}
\end{abstract}

\section{\label{sec:Intro}Introduction}

It is widely believed that the unique properties of high-$T_c$ superconducting (HTSC) cuprates originate from their common structural element, the CuO$_2$ layer. Another type of copper–oxygen layer, the CuO monolayer, has been synthesized in several studies~\cite{Kano2017,Yin2017,Kvashnin2019}. The CuO monolayer shares many characteristics with the CuO$_2$ layer, including the same atomic composition, the presence of Cu–O–Cu structural units responsible for the superexchange interaction, and the same $d^9p^6$ configuration. The similarity between CuO and CuO$_2$ monolayers suggests that a CuO monolayer may potentially exhibit properties analogous to those of HTSC cuprates. Investigating the electronic structure and possible superconducting phase in CuO monolayers, and comparing them with the corresponding properties of HTSC cuprates, could help identify the key factors responsible for high-temperature superconductivity and the pseudogap state in copper–oxygen layers.

To date, experimental studies have not provided information on the electronic properties of CuO monolayers, and therefore the electronic structure of copper oxide CuO remains poorly understood. In particular, it is unclear whether strong electron correlations (SEC) are present in CuO monolayers, what is the magnitude of the Coulomb interactions, what is the orbital character of the low-energy excitations, whether a band gap exists, and, if so, what size does it have and what is the nature of it. 

The electronic properties of transition-metal oxides are governed by the ratios of the charge-transfer energy $\Delta$, the hopping integral $t$, and the Coulomb interaction $U$. The values of these parameters depend on the atomic composition of the compound and the symmetry of the local environment of the central transition-metal atom, such as copper, nickel, or cobalt~\cite{Zaanen1985}. In HTSC cuprates, the band gap is generally considered to be of the charge-transfer type, and the top of the valence band is formed by planar oxygen $p_x$ and $p_y$-orbitals hybridized with the copper ${d_{x^2-y^2}}$ orbital. The main energy parameters controlling the electronic structure of HTSC cuprates are the charge-transfer energy $\Delta=\epsilon_{d_{x^2-y^2}}-\epsilon_p$, where $\varepsilon_{d_{x^2-y^2}}$ and $\varepsilon_p$ are the on-site energies of the copper ${d_{x^2-y^2}}$-orbital and oxygen $p_x$-, $p_y$-orbitals, respectively; the copper–oxygen and oxygen–oxygen hopping integrals $t_{pd}$ and $t_{pp}$; and the intraorbital Coulomb repulsion $U_d$ for the ${d_{x^2-y^2}}$-orbital.

The different crystal lattices and local environments in the CuO$_2$ planes of cuprates and in CuO monolayers suggest that the electronic structure of CuO monolayers may differ significantly from that of cuprates. To describe the electronic structure of a CuO monolayer, it is therefore necessary to consider a larger set of copper and oxygen orbitals and a broader range of energy parameters, since it is not yet clear which orbitals play the dominant role in the formation of low-energy excitations. In particular, all five Cu $3d$ orbitals and all three O $2p$ orbitals must be taken into account. The most appropriate framework for describing such transition-metal compounds is the multiband $p$-$d$ model. The on-site energies and hopping integrals for the eight-band $p$-$d$ model based on Cu $3d$ and O $2p$ orbitals have been obtained from \textit{ab initio} calculations in Ref.~\cite{Slobodchikov2023}. The values of the Coulomb parameters remain unknown, although the electronic structure is known to be strongly dependent on them~\cite{Makarov2025_J}.

In this paper, we study the electronic structure of the CuO monolayer as a function of Coulomb parameters and hopping integrals, and identify the regions of these parameters where either an insulating or a metallic state can occur. We construct a map of the magnitude and type of the band gap within the parameter regions, highlighting how Coulomb interactions on copper and oxygen, as well as their ratio, affect the electronic structure. Additionally, we examine the influence of the hopping integral on the realization of a metallic state.

The paper is organized into five sections. Section~\ref{sec:method} presents the Hamiltonian of the eight-band $p-d$ model in the hole representation, expressed in terms of molecular oxygen orbitals. In Section~\ref{sec:levels}, we discuss the energy structure of local multiparticle states of copper and oxygen, as well as quasiparticle excitations between them. Section~\ref{sec:Ud_Up} introduces the map of the band gap type and the surface of the band gap magnitude, along with the orbitals at the top of the valence band, within the space of Coulomb parameters for copper and oxygen, and also presents the band structure at four characteristic points in this space. Section~\ref{sec:Ud_t} is devoted to exploring the influence of hopping integrals on the band gap for various ratios of Coulomb parameters on copper and oxygen. The main results of the paper are summarized in the conclusion.

\section{\label{sec:method} The eight-band p-d model Hamiltonian for the CuO monolayer}

The CuO monolayer has a planar square crystal lattice with the $D_{4h}$ point group. The electron system of the CuO monolayer is based on five copper $3d$ orbitals ${d_{{x^2} - {y^2}}}$, ${d_{3{z^2} - {r^2}}}$, ${d_{xy}}$, ${d_{xz}}$, ${d_{yz}}$ and three oxygen $2p$ orbitals ${p_x}$, ${p_y}$, ${p_z}$ on each corresponding atom. Since each oxygen atomic orbital belongs to four unit cells, it is necessary to perform an orthogonalization procedure. As a result of this procedure, the atomic orbitals of oxygen are replaced by the molecular orbitals ${\alpha}$, ${\beta}$, ${\gamma}$~\cite{Makarov2025_J,Makarov2025_P}. The Hamiltonian of the eight-band p-d model for the CuO monolayer in terms of molecular oxygen orbitals in the hole representation has the form~\cite{Makarov2025_J,Makarov2025_P}:
\widetext
\begin{eqnarray}
{H^{\left( h \right)}}& = &{\varepsilon _0} - \sum\limits_{{\bf{fR}}\zeta \zeta '\sigma } {\left( {{\delta _{0{\bf{R}}}}\left( {\varepsilon _{d\zeta }^{\left( h \right)} - \mu } \right) + \left( {1 - {\delta _{0{\bf{R}}}}} \right){t_{\zeta \zeta '}}\left( {\bf{R}} \right)} \right)d_{\zeta {\bf{f}}\sigma }^\dag {d_{\zeta '\left( {{\bf{f}} + {\bf{R}}} \right)\sigma }}}  - \\\nonumber
&& - \sum\limits_{{\bf{fR}}ij\sigma } {\left( {{\delta _{ij}}\left( {\nu _{\bf{R}}^{\left( i \right)} - \mu } \right) + \left( {1 - {\delta _{ij}}} \right)\nu _{\bf{R}}^{\left( {ij} \right)}} \right)\rho _{i{\bf{f}}\sigma }^\dag {\rho _{j\left( {{\bf{f}} + {\bf{R}}} \right)\sigma }}}  - \sum\limits_{{\bf{fR}}\lambda j\sigma } {\left( {\kappa _{\bf{R}}^{\left( {\zeta {\rho _j}} \right)}d_{\zeta {\bf{f}}\sigma }^\dag {\rho _{j\left( {{\bf{f}} + {\bf{R}}} \right)\sigma }} + h.c.} \right)}  + \\\nonumber
&& + \sum\limits_{{\bf{f}}\sigma \sigma '} {\left\{ {\sum\limits_{\zeta \zeta '} {\left[ {\left( {{\delta _{\zeta \zeta '}}{\delta _{\sigma \sigma '}}{U_d} + \frac{1}{2}\left( {1 - {\delta _{\zeta \zeta '}}} \right){V_d}} \right)n_{\zeta {\bf{f}}\sigma }^{\left( d \right)}n_{\zeta '{\bf{f}}\sigma '}^{\left( d \right)} - \frac{1}{2}{J_d}d_{\zeta {\bf{f}}\sigma }^\dag {d_{\zeta {\bf{f}}\sigma '}}d_{\zeta '{\bf{f}}\sigma '}^\dag {d_{\zeta '{\bf{f}}\sigma }}} \right]} } \right.}  + \\\nonumber
&& + \sum\limits_{{\bf{fghr}}} {\sum\limits_{ii'jj'} {{U_p}\Psi _{{\bf{fghr}}}^{{\rho _i}{\rho _{i'}}{\rho _j}{\rho _{j'}}}\rho _{i{\bf{f}}\sigma }^\dag {\rho _{i'{\bf{g}}\sigma }}\rho _{j{\bf{h}}\sigma '}^\dag {\rho _{j'{\bf{r}}\sigma '}}} }  + \sum\limits_{{\bf{fgg'}}\zeta ij\sigma \sigma '} {{V_{pd}}\Phi _{{\bf{fgg'}}}^{{\rho _i}{\rho _j}}d_{\zeta {\bf{f}}\sigma }^\dag {d_{\zeta {\bf{f}}\sigma }}\rho _{i{\bf{g}}\sigma '}^\dag {\rho _{j{\bf{g'}}\sigma '}}} ,
\label{eq:Hamiltonian}
\end{eqnarray}
\endwidetext
Here the indices $\zeta $, $\zeta '$ - denote the copper $d$-orbitals, and ${\rho _j}$ with $j = 1,2,3$ run through the values of three molecular oxygen orbitals ${\alpha}$, ${\beta}$, ${\gamma}$. The index ${\bf{f}}$ denotes the position of the CuO cluster in the flat square lattice of the CuO monolayer, and ${\bf{R}}$ is the vector by which the other cluster is shifted relative to the cluster ${\bf{f}}$. $d_{\lambda {\bf{f}}\sigma }^\dag $($\rho _{j{\bf{f}}\sigma }^\dag $), ${d_{\lambda {\bf{f}}\sigma }}$ (${\rho _{j{\bf{f}}\sigma }}$), $n_{\zeta {\bf{f}}\sigma }^{\left( d \right)}$ ($n_{j{\bf{f}}\sigma }^{\left( p \right)}$), are the operators of creation, annihilation, and number of holes on the copper (oxygen) orbital $ \zeta $(${\rho _j}$) with the spin projection $\sigma $. $\varepsilon _{d\zeta }^{\left( h \right)}$ ($\nu _{\bf{R}}^{\left( i \right)}$) is the on-site energy of a hole on the copper (molecular oxygen) orbitals, ${t_{\zeta \zeta '}}$ ($\nu _{\bf{R}}^{\left( {ij} \right)}$) are the integrals of hopping between the copper (oxygen) orbitals $\zeta $ and $\zeta '$ (${\rho _i}$ and ${\rho _j}$), the expressions for these energies, as well as the structure factors $\Psi _{{\bf{fghr}}}^{{\rho _i}{\rho _{i'}}{\rho _j}{\rho _{j'}}}$ and $\Phi _{{\bf{fgg'}}}^{{\rho _i}{\rho _j}}$ are given in the work~\cite{Makarov2025_J}. The Hamiltonian contains five types of Coulomb interactions: intra-atomic intra-orbital ${U_d}$, inter-orbital ${V_d}$, and Hund interactions ${J_d}$ on copper, intra-atomic interactions on oxygen ${U_p}$, and interatomic interactions between copper $d$- and oxygen $p$-orbitals ${V_{pd}}$. 

To take into account SEC that may be present in the CuO monolayer, we employ the generalized tight-binding (GTB) method~\cite{Ovchinnikov89,Gavrichkov00,Korshunov05}. In the GTB method, the crystal lattice is divided into individual clusters, and the total Hamiltonian is expressed as the sum of intra-cluster Hamiltonians and the Hamiltonian for inter-cluster interactions. In this work, the CuO unit cell is chosen as a single cluster. The multiparticle cluster eigenstates are then calculated using exact diagonalization. The electron is represented as a sum of quasiparticle excitations between initial and final cluster eigenstates $\left| q \right\rangle $ and $\left| q' \right\rangle $, in which the particle number $n$ differs by one. Each quasiparticle excitation is described by the Hubbard operators $X^{q'q}_{\bf{f}}$:
\begin{equation}\label{eq:anih_Hub}
{a_{\bf{f}}} = \sum\limits_{q'q} {\left\langle q' \right|{a_{\bf{f}}}\left| q \right\rangle \left| q' \right\rangle \left\langle q \right|}  = \sum\limits_{q'q} {\left\langle q' \right|{a_{\bf{f}}}\left| q \right\rangle X_{\bf{f}}^{q'q}}.
\end{equation}
Finally, we rewrite the total Hamiltonian in terms of Hubbard operators. The electronic structure of quasiparticle excitations is calculated using the equations of motion method for Green’s functions constructed from Hubbard operators within the multiband Hubbard model. This multiband Hubbard model includes all quasiparticle excitations between zero-, single-, and two-hole eigenstates. The resulting system of equations of motion is decoupled within the Hubbard I approximation~\cite{Makarov2025_J}.
\begin{figure*}
\includegraphics[width=0.64\linewidth]{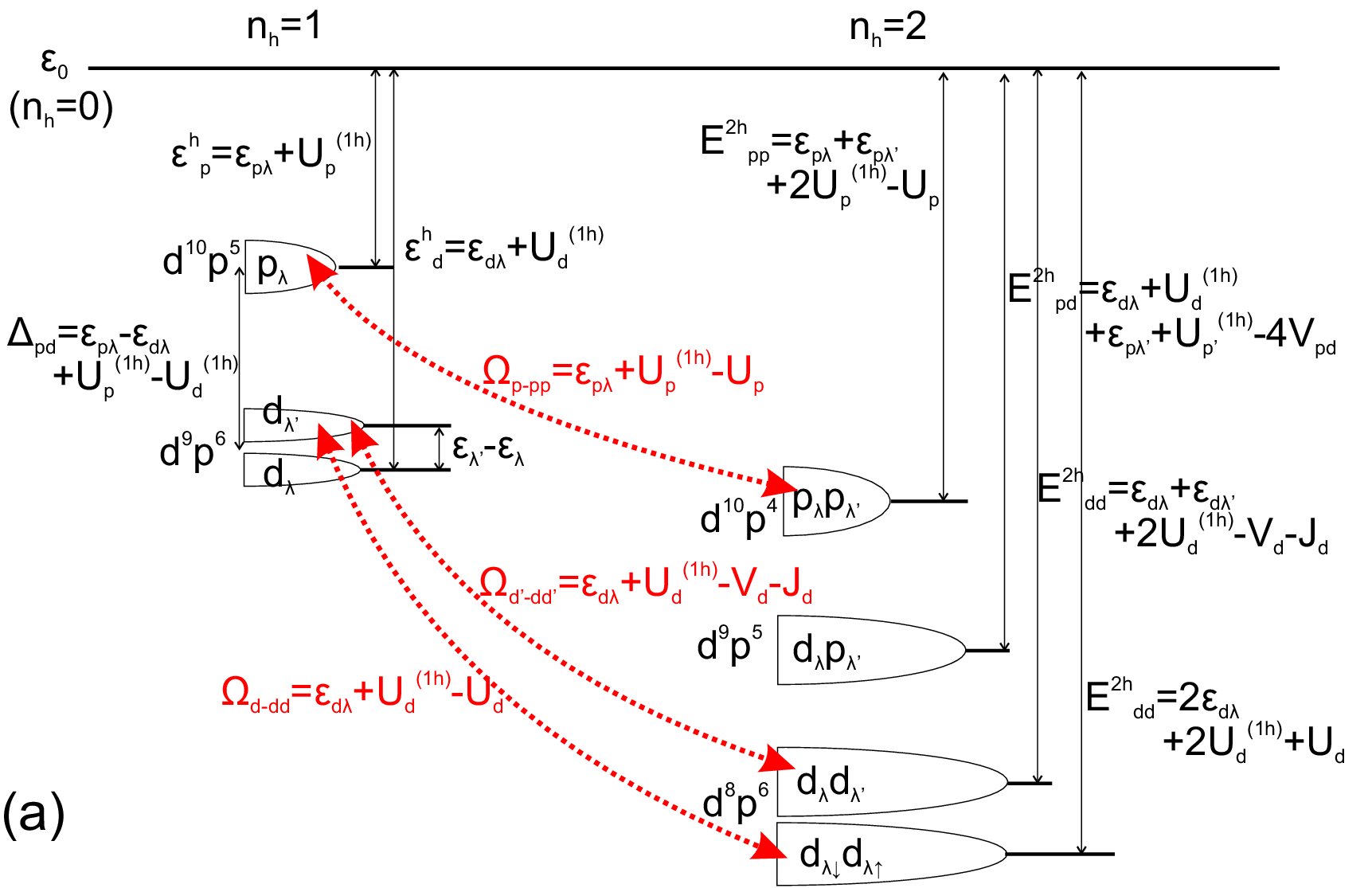}
\includegraphics[width=0.35\linewidth]{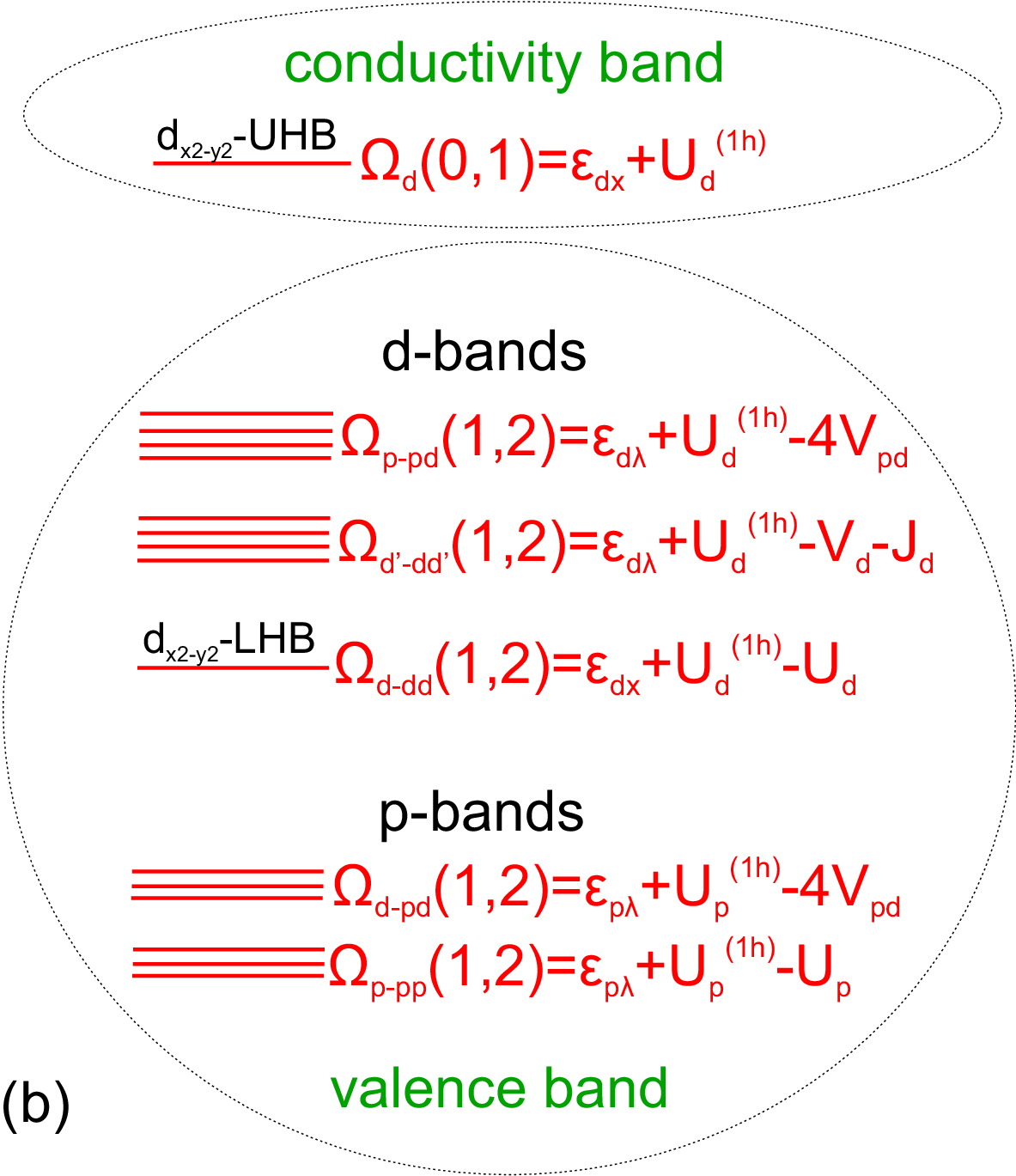}
\caption{\label{fig:levels} (Color online) (a) The schematic energy structure of the CuO cluster eigenstates with number of holes $n_h=0,1,2$ (horizontal black lines) and some local quasiparticle excitations between them with the energy $\Omega_{\lambda}$ and the orbital character $\lambda$. (b) The schematic energy structure of dispersionless quasiparticle excitations.}
\end{figure*}
\section{\label{sec:levels}The energy structure of local many-body copper and oxygen states and dispersionless quasiparticle excitations}
The electronic structure is formed by quasiparticle excitations between the $16$- and $15$-electron cluster eigenstates for the conductivity band and between the $15$- and $14$-electron eigenstates for the upper part of the valence band. However, it is inconvenient to work with multiparticle eigenstates in the electron representation. It is therefore more convenient to use the hole representation.
The hole representation is defined with respect to the vacuum hole state ${\left| 0 \right\rangle _h}$, corresponding to the $d^{10}p^6$ configuration, in which all copper and oxygen orbitals are completely filled with electrons. In this representation, the electronic structure is formed by quasiparticle excitations between the $0$- and $1$-hole cluster eigenstates for the conductivity band and between the $1$- and $2$-hole eigenstates for the upper part of the valence band.

The energy of the vacuum hole state, ${\varepsilon _0}$ (the upper horizontal line in Fig.~\ref{fig:levels}a), is given by the sum of the on-site energies of $16$ electrons and the Coulomb interactions among them~\cite{Makarov2025_J,Makarov2025_P}. The energy of a $15$-electron (or single-hole) cluster eigenstate is obtained by reducing the vacuum hole state energy ${\varepsilon _0}$ by the on-site energy of the electron removed from a given orbital and by the sum of all Coulomb interactions in which this electron participated. A single hole can be located on either a copper or an oxygen orbital.
The energy of states with a hole on a $d_{\lambda}$ orbital (the $d$ states with the $d^9p^6$ configuration) is
$\varepsilon _d^{\left( h \right)} = {\varepsilon _0} - {\varepsilon _{d{\lambda}}} - U_{d}^{\left( {1h} \right)}$ 
(Fig.~\ref{fig:levels}a), where ${\varepsilon _{d{\lambda}}}$ is the on-site energy of an electron on copper ${d_{\lambda}}$-orbital,
\begin{equation}\label{eq:Ud1h}
U_{d}^{\left( {1h} \right)}={U_d} + 8{V_d} + 8{J_d} + 6z{V_{pd}}
\end{equation}
is the total Coulomb interaction energy of the $d$ electron, and $z=4$ is the number of nearest oxygen atoms.
The ${d^{10}}{p^5}$ configuration, corresponding to a hole on a $p_{\lambda}$ orbital (the $p$ state), has the energy
$\varepsilon_p^{\left( h \right)} = {\varepsilon _0} - {\varepsilon _{p{\lambda}}} - U_{p}^{\left( {1h} \right)}$, where ${\varepsilon _{p{\lambda}}}$ is the on-site energy of an electron on oxygen ${p_{\lambda}}$-orbital,
\begin{equation}\label{eq:Up1h}
U_{p}^{\left( {1h} \right)}=5{U_p} + 10z{V_{pd}}
\end{equation}
is the total Coulomb interaction energy of the $p$ electron, and here $z=4$ is the number of nearest copper atoms.
The charge-transfer energy between copper and oxygen orbitals is therefore not simply given by the difference in on-site energies, ${\varepsilon _p} - {\varepsilon _d}$, but also depends on the difference in Coulomb interaction energies. It is defined as
${\Delta _{pd}} = {\varepsilon _p} - {\varepsilon _d} + U_{p}^{\left( {1h} \right)}-U_{d}^{\left( {1h} \right)}$. 
Different copper (oxygen) orbitals are separated by the crystal-field splittings ${\Delta _{d \lambda d \lambda'}}={\varepsilon _{d\lambda'}}-{\varepsilon _{d\lambda}}$ (${\Delta _{p \lambda p \lambda'}}={\varepsilon _{p \lambda'}}-{\varepsilon _{p \lambda}}$), respectively.
 
Thus, the on-site hole energies, $\varepsilon _d^{\left( h \right)}$ and $\varepsilon _p^{\left( h \right)}$, depend not only on the on-site electron energies but also on the Coulomb parameters (Fig.~\ref{fig:levels}a). Due to their large values in SEC systems, Coulomb interactions play a crucial role in the formation of the band structure.
First, let us discuss the energy structure of the local single-hole states in the system without Coulomb interactions. \textit{Ab initio} calculations~\cite{Makarov2025_J} show that the electron ${d_{x^2-y^2}}$-orbital has the highest on-site energy, making the ground single-hole eigenstate the one with the hole on the ${d_{x^2-y^2}}$-orbital. The next excited single-hole eigenstates are those with holes on the ${d_{3{z^2} - {r^2}}}$, ${d_{xy}}$, ${d_{xz}}$, and ${d_{yz}}$-orbitals. The highest-energy single-hole eigenstates are formed by the oxygen $p_x$-, $p_y$-, $p_z$-orbitals.

When Coulomb interactions are taken into account, the energy structure of the local cluster eigenstates can change. The ratio between the Coulomb terms $U_{d}^{\left( {1h} \right)}$ and $U_{p}^{\left( {1h} \right)}$ entering the cluster eigenenergies $\varepsilon _d^{\left( h \right)}$ and $\varepsilon _p^{\left( h \right)}$ determines whether the $d$ or $p$ states lie higher or lower in energy. However, it is more meaningful to consider the relationship between the two groups of Coulomb interaction parameters, $U'_d$ and $U'_p$.
The first group, ${U'_d}$, includes the parameters ${U_d}$, ${V_d}$, ${J_d}$. These interactions increase the energy of copper orbitals relative to that of oxygen orbitals. The second group, ${U'_p} = \left\{ {{U_p},{V_{pd}}} \right\}$, increases the energy of electrons in oxygen orbitals relative to those in copper orbitals. It is generally accepted that $U'_d$ dominates over $U'_p$ in the CuO$_2$ layers. In this case, the single-hole cluster eigenstates with a hole on $d$ orbitals lie lower in energy than the corresponding $p$ states. Conversely, if $U'_p$ dominates over $U'_d$, the energy of the eigenstate with a hole on a $p$ orbital becomes lower than that of the $d$ states, and such a $p$-type state may become the ground single-hole eigenstate.
To simplify the analysis of the influence of $U'_d$ and $U'_p$ on the electronic structure, we adopt the following relations between Coulomb parameters within each group:
$U_d=U'_d$, ${V_d} = {7 \mathord{\left/
 {\vphantom {7 {9{U_d}}}} \right.
 \kern-\nulldelimiterspace} {9{U_d}}}$, ${J_d} = -{1 \mathord{\left/
 {\vphantom {1 {9{U_d}}}} \right.
 \kern-\nulldelimiterspace} {9{U_d}}}$, $U_p=U'_p$, ${V_{pd}} = {1 \mathord{\left/
 {\vphantom {1 {3{U_p}}}} \right.
 \kern-\nulldelimiterspace} {3{U_p}}}$.

Two holes in the CuO cluster with $14$ electrons can form three configurations: ${d^8}{p^6}$, ${d^{10}}{p^4}$ and ${d^9}{p^5}$ (Fig.~\ref{fig:levels}a). Neglecting hopping processes, the configuration with two holes on copper orbitals $\lambda$ and $\lambda'$ has the energy
${E^{2d}_{\lambda \lambda'}} = {\varepsilon _0} - {\varepsilon _{d\lambda}} -{\varepsilon _{d\lambda'}} - 2U_{d}^{\left( {1h} \right)} + {\delta_{\lambda \lambda'}}{U_d}+{\left( 1- {\delta_{\lambda \lambda'}}\right)}{\left( {V_d}+ {J_d}\right)}$. 
It follows that the energies of these $dd$ (two holes on $d$ orbitals) CuO cluster eigenstates depend on the Coulomb interaction parameters ${U'_d}$.
The analogous $pp$ configurations, with two holes on oxygen orbitals $\lambda$ and $\lambda'$, have the energy
${E^{2p}_{\lambda \lambda'}} = {\varepsilon _0} - {\varepsilon _{p\lambda}} -{\varepsilon _{p\lambda'}} - 2U_{p{\lambda}}^{\left( {1h} \right)} + {\delta_{\lambda \lambda'}}{U_p}$. 
The energies of these $pp$ eigenstates depend on the Coulomb interaction parameters ${U'_p}$.
The energy of the mixed ${d^9}{p^5}$ configuration, neglecting hopping, is given by
${E^{pd}_{\lambda \lambda'}} = {\varepsilon _0} - {\varepsilon _{d\lambda}} -{\varepsilon _{p\lambda'}} - U_{d}^{\left( {1h} \right)}-U_{p}^{\left( {1h} \right)}$. 
These three energies, ${E^{2d}_{\lambda \lambda'}}$, ${E^{2p}_{\lambda \lambda'}}$, ${E^{pd}_{\lambda \lambda'}}$, define three groups of local eigenstates with predominantly $dd$, $pp$, and $pd$ character, respectively. The energy gaps between these groups are determined less by the difference between the on-site energies $\varepsilon _{d}$ and $\varepsilon _{p}$ than by the difference between the two categories of Coulomb interactions, ${U'_d}$ and ${U'_p}$.
In the region of Coulomb parameters where one category of interaction strongly dominates over the other (typically ${U'_d}>{U'_p}$), the $dd$ and $pp$ eigenstates retain predominantly pure $d$ and $p$ character, respectively, even when hybridization between $d$ and $p$ orbitals is included, since ${U'_d},{U'_p}\gg t$.

Electron bands are formed by quasiparticle excitations between cluster eigenstates (red dashed arrows in Fig.~\ref{fig:levels}a). Excitations between the zero- and single-hole eigenstates form the conductivity band (Fig.~\ref{fig:levels}b), while excitations between the single- and two-hole eigenstates form the valence band (Fig.~\ref{fig:levels}b). The positions of these bands are determined by the corresponding dispersionless excitation energies, given by the difference between the energies of the final and initial states,
$\Omega \left( {q'q} \right) = {E \left( {n+1, q'} \right)} - {E \left( {n, q} \right)}$. 
The orbital character of the excitations ($d$, $p$, or mixed $pd$) is determined by the orbital composition of the initial and final states involved in each excitation.

First, let us determine the energy structure of quasiparticle excitations without interorbital hybridization.
The quasiparticle excitation associated with the ${d_{{x^2} - {y^2}}}$-orbital splits into the lower Hubbard band (LHB) and the upper Hubbard band (UHB), with energies
${\Omega _{d - dd}}={\varepsilon _{d\left( {{x^2} - {y^2}} \right)}}+U_{d}^{\left( {1h} \right)}-{U_d}$ and ${\Omega _{d\left( {{x^2} - {y^2}} \right)}}={\varepsilon _{d\left( {{x^2} - {y^2}} \right)}} + U_{d{}}^{\left( {1h} \right)}$, 
respectively. The ${d_{{x^2} - {y^2}}}$-UHB is the conductivity band, while the ${d_{{x^2} - {y^2}}}$-LHB lies in the valence band.
Two other major groups of bands can also be distinguished within the valence band: the $d$-bands and $p$-bands. The $d$-bands are predominantly formed by the $d$-orbitals (${d_{3{z^2} - {r^2}}}$, ${d_{xy}}$, ${d_{xz}}$, ${d_{yz}}$), while the $p$-bands are formed by the oxygen $p$-orbitals (the molecular oxygen orbitals $\alpha$, $\beta$, $\gamma$). These $d$- and $p$-bands can be further divided into smaller blocks based on the types of interactions contributing to their energy.
The $d$-orbitals ${d_{3{z^2} - {r^2}}}$, ${d_{xy}}$, ${d_{xz}}$, ${d_{yz}}$ are fully occupied, and their UHB has zero spectral weight. The excitations involving these fully occupied $d$-orbitals, between the single-hole $d$-states and the two-hole $dd$-states, have energy
${\Omega _{d' - dd'}}={\varepsilon _{d\lambda}}+U_{d}^{\left( {1h} \right)}-{V_d}-{J_d}$ (Fig.~\ref{fig:levels}b). The excitations of the $d$-type between the single-hole $p$-states and the two-hole $pd$-states have the energy
${\Omega _{p - pd}}={\varepsilon _{d\lambda}}+U_{d}^{\left( {1h} \right)}-4{V_{pd}}$ (Fig.~\ref{fig:levels}b). The excitations with $p$-orbital character, between the single-hole $d$-states and the two-hole $pd$-states, have the energy  ${\Omega _{d - pd}}={\varepsilon _{p\lambda}}+U_{p}^{\left( {1h} \right)}-4{V_{pd}}$ (Fig.~\ref{fig:levels}b). Finally, the excitations of $p$-type between the single-hole $p$-states and the two-hole $pp$-states have the energy ${\Omega _{p - pp}}={\varepsilon _{p\lambda}}+U_{p}^{\left( {1h} \right)}-{U_p}$ (Fig.~\ref{fig:levels}b).

The positions of the $d$- and $p$-bands are primarily determined by the ratio of $U'_d$ and $U'_p$, and to a lesser extent by the ratio of $\varepsilon_d$ and $\varepsilon_p$, since Coulomb interactions are much larger than the on-site energies. Without orbital hybridization, the arrangement of the bands, characterized by orbitals $\lambda$ and $\lambda'$, relative to each other within each separate block of $d$- or $p$-bands, is defined by the ratio of the on-site energies $\varepsilon_{d{\lambda}}$ and $\varepsilon_{d{\lambda'}}$.
When orbital hybridization is taken into account, the arrangement of the $d$-bands depends more strongly on the effects of $p-d$ and $d-d$ hybridization. The strongest hybridization occurs between $d$- and $p$-orbitals (with the largest hopping integral $t_{pd}=1.349$~eV~\cite{Makarov2025_J}). As a result, the states of the $d$- and $p$-bands become significantly mixed, leading to changes in the bandwidth, dispersion, spectral weight distribution, and the contributions of different orbitals to states with various wave vectors. The degree of these changes depends on the energy gap between the $d$- and $p$-bands and, consequently, on the ratio between $U'_d$ and $U'_p$.
Thus, the hybridization effect from smaller hopping integrals may be stronger if the interacting bands are closer to each other than the bands of orbitals with greater overlap. If the $d-d$ hybridization effects predominate, the ${d_{xy}}$-band will be the widest, since the hopping integral $t\left( {d_{xy}},{d_{xy}} \right)=0.243$~eV is the largest among the $d$-orbitals~\cite{Makarov2025_J}. Therefore, the ${d_{xy}}$-states will appear at the top of the block of $d$-bands. On the other hand, if the $p-d$ hybridization effects are stronger than the $d-d$ hybridization effects, the bands formed by ${d_{xz}}$-, ${d_{yz}}$-, and oxygen $p$-orbitals will move to the top of the block of $d$-bands.
\begin{figure*}
\includegraphics[width=0.5\linewidth]{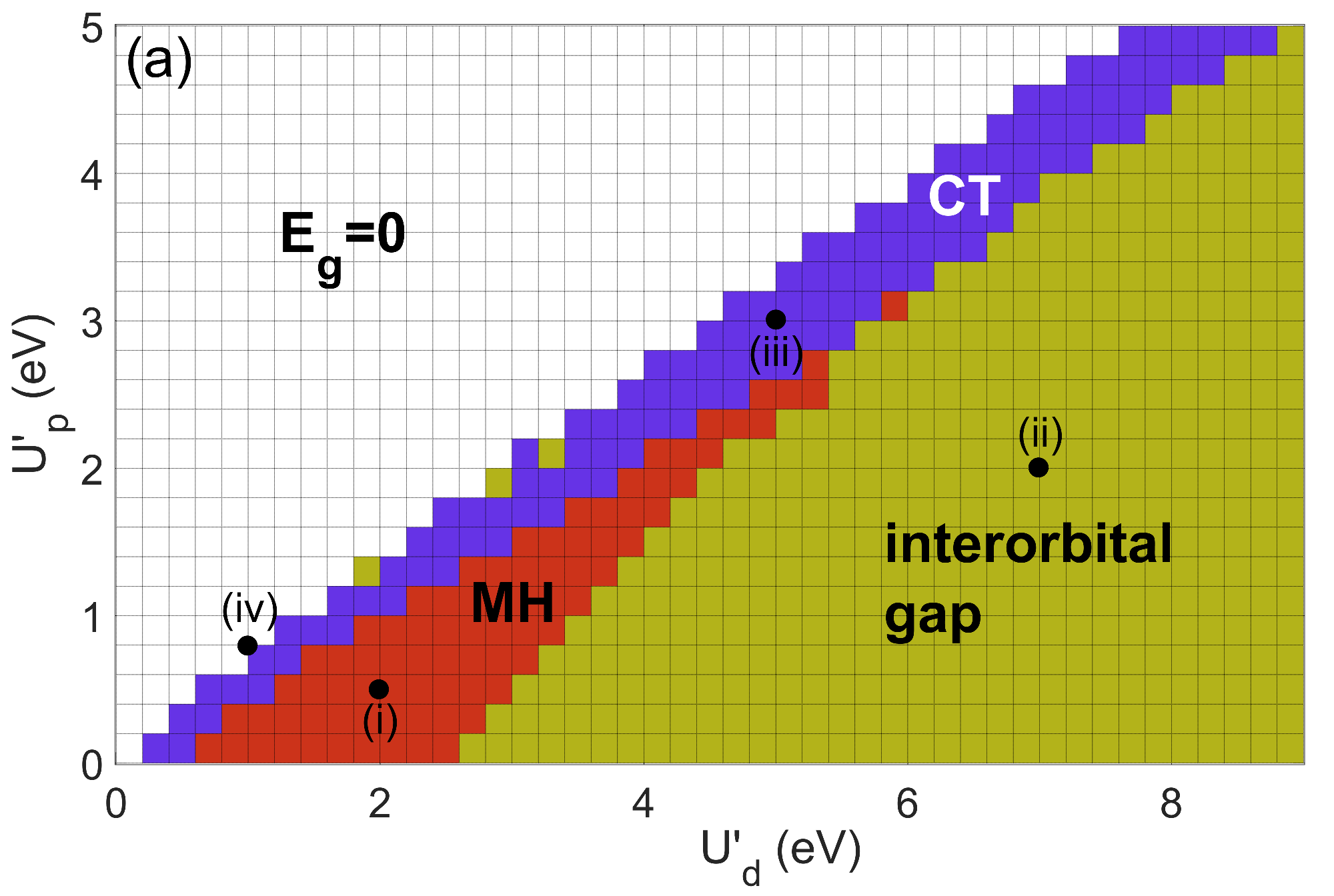}
\includegraphics[width=0.49\linewidth]{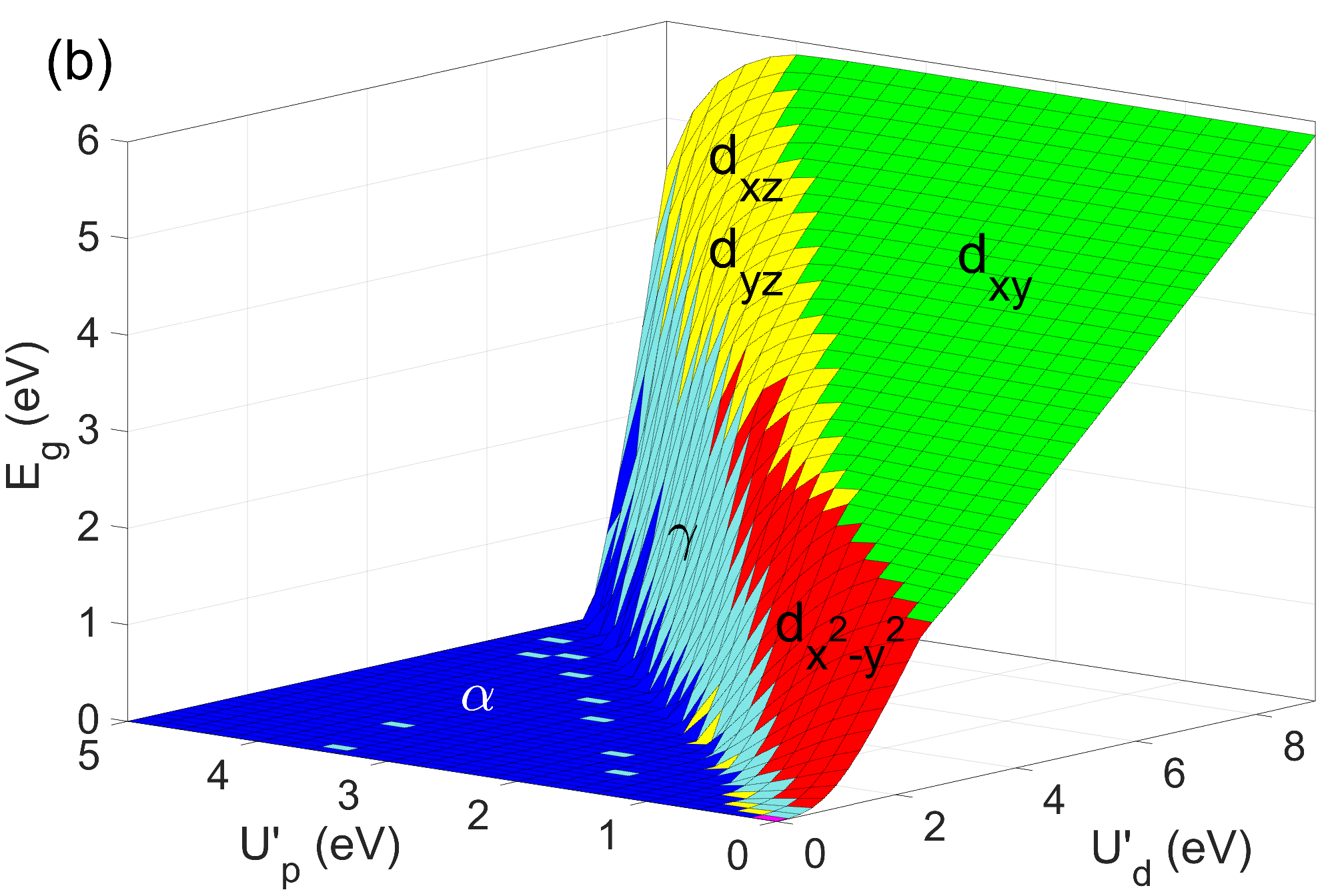}
\caption{\label{fig:pd_Ud_Up} (Color online) (a) The map of the band gap type in the space of Coulomb parameters $U'_d$ and $U'_p$. The following notations are used: MH - Mott-Hubbard, CT - charge-transfer type of the band gap. Interorbital gap is opened between the ${d_{{x^2} - {y^2}}}$-$\beta$-UHB and the bands of the fully occupied $d$-orbitals ${d_{3{z^2} - {r^2}}}$, ${d_{xy}}$, ${d_{xz}}$, ${d_{yz}}$ in the valence band. (b) The surface of band gap magnitude and the orbitals which form the states on the top of the valence band in the space of Coulomb parameters $U'_d$ and $U'_p$. (i)-(iv) are the points in each region, for which the band structure is shown in the next figure.}
\end{figure*}

\begin{figure*}
\includegraphics[width=0.5\linewidth]{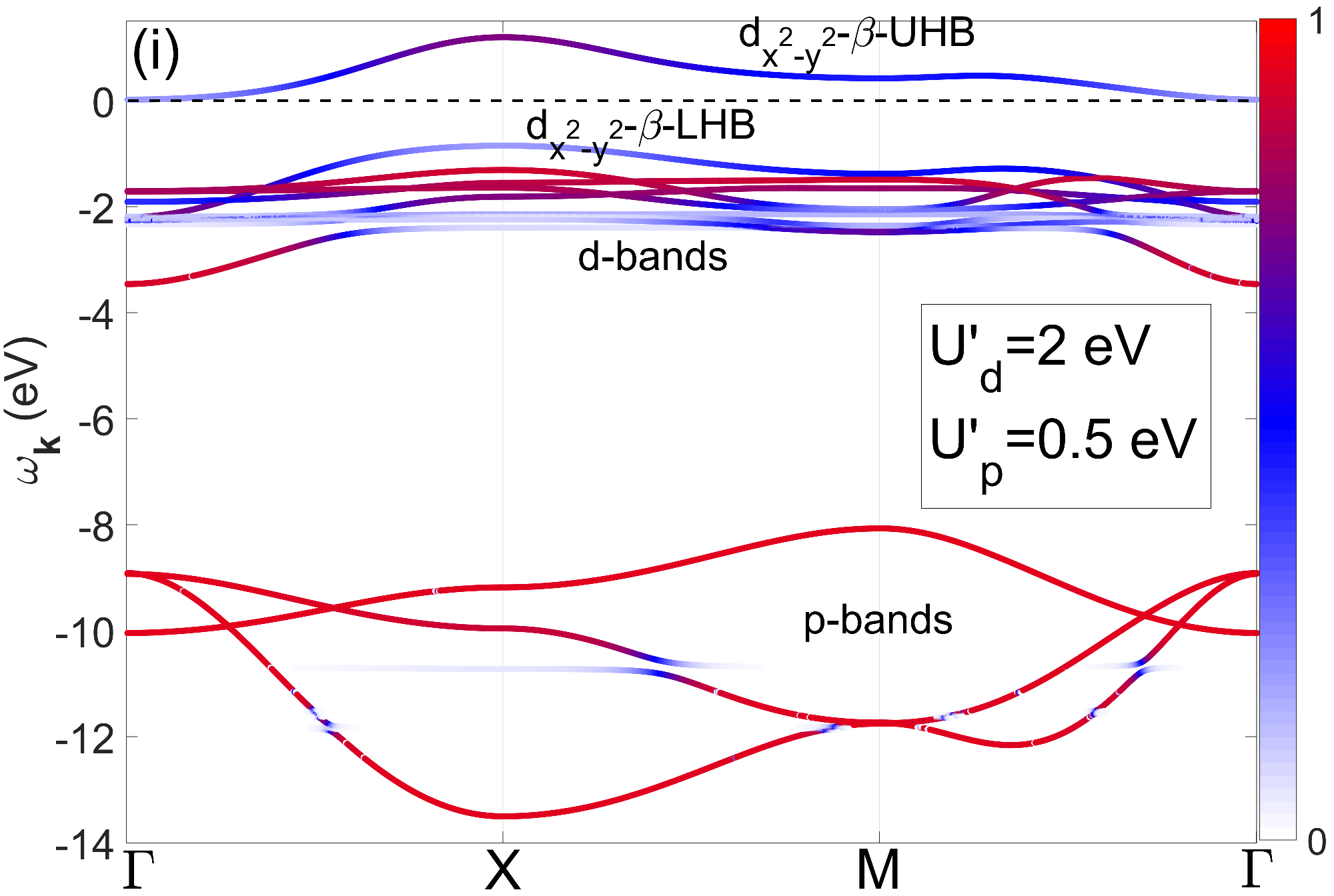}
\includegraphics[width=0.5\linewidth]{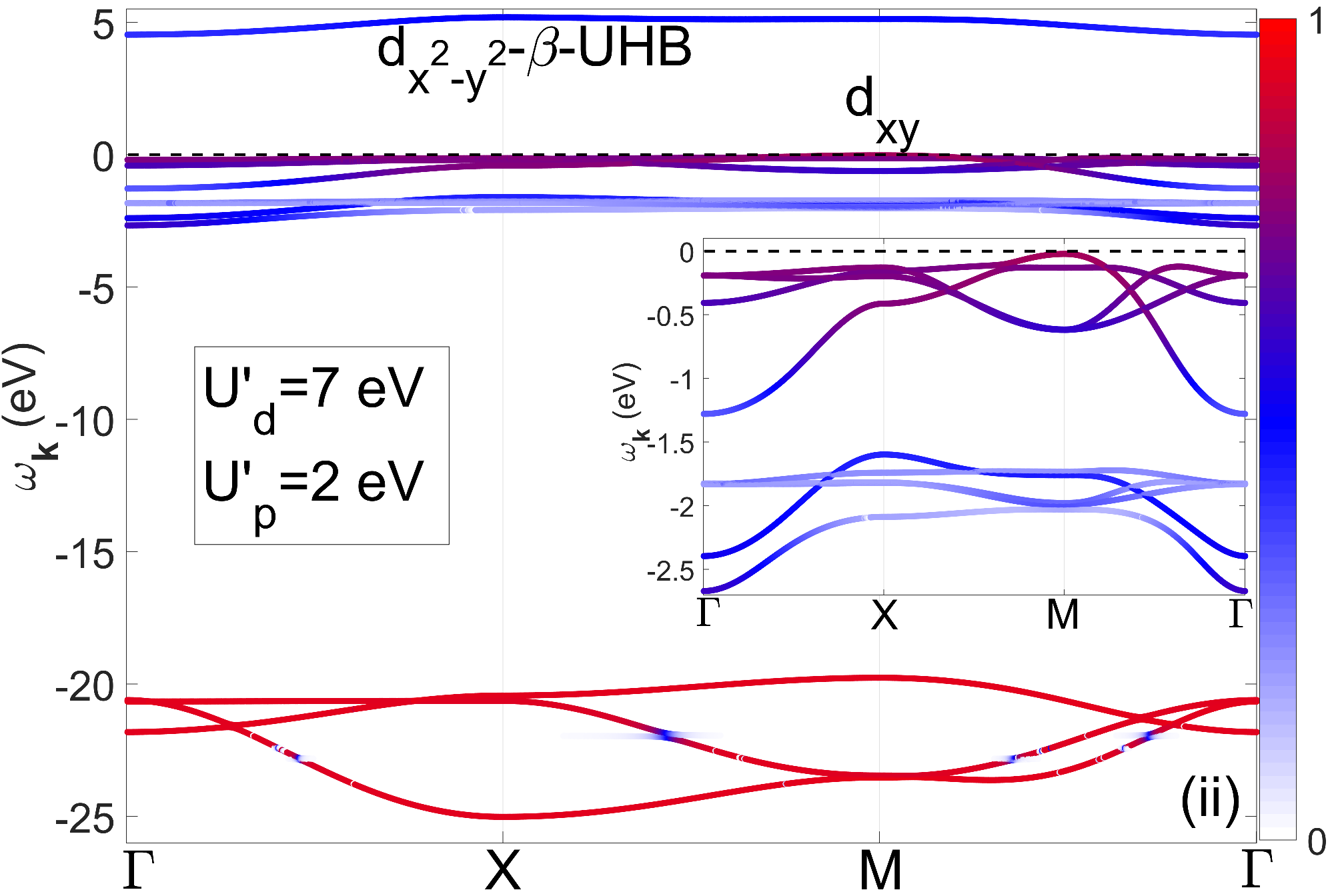}
\includegraphics[width=0.5\linewidth]{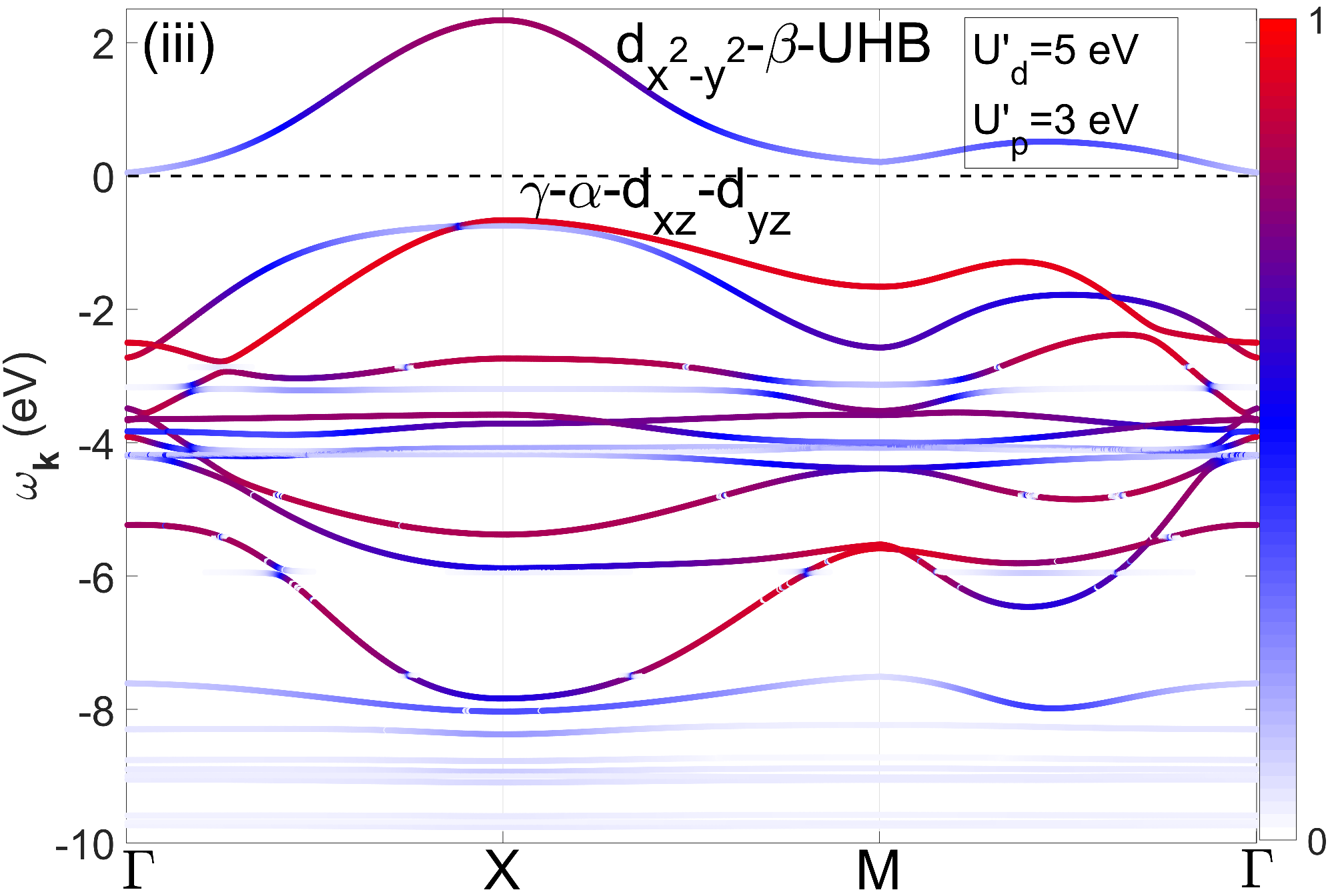}
\includegraphics[width=0.5\linewidth]{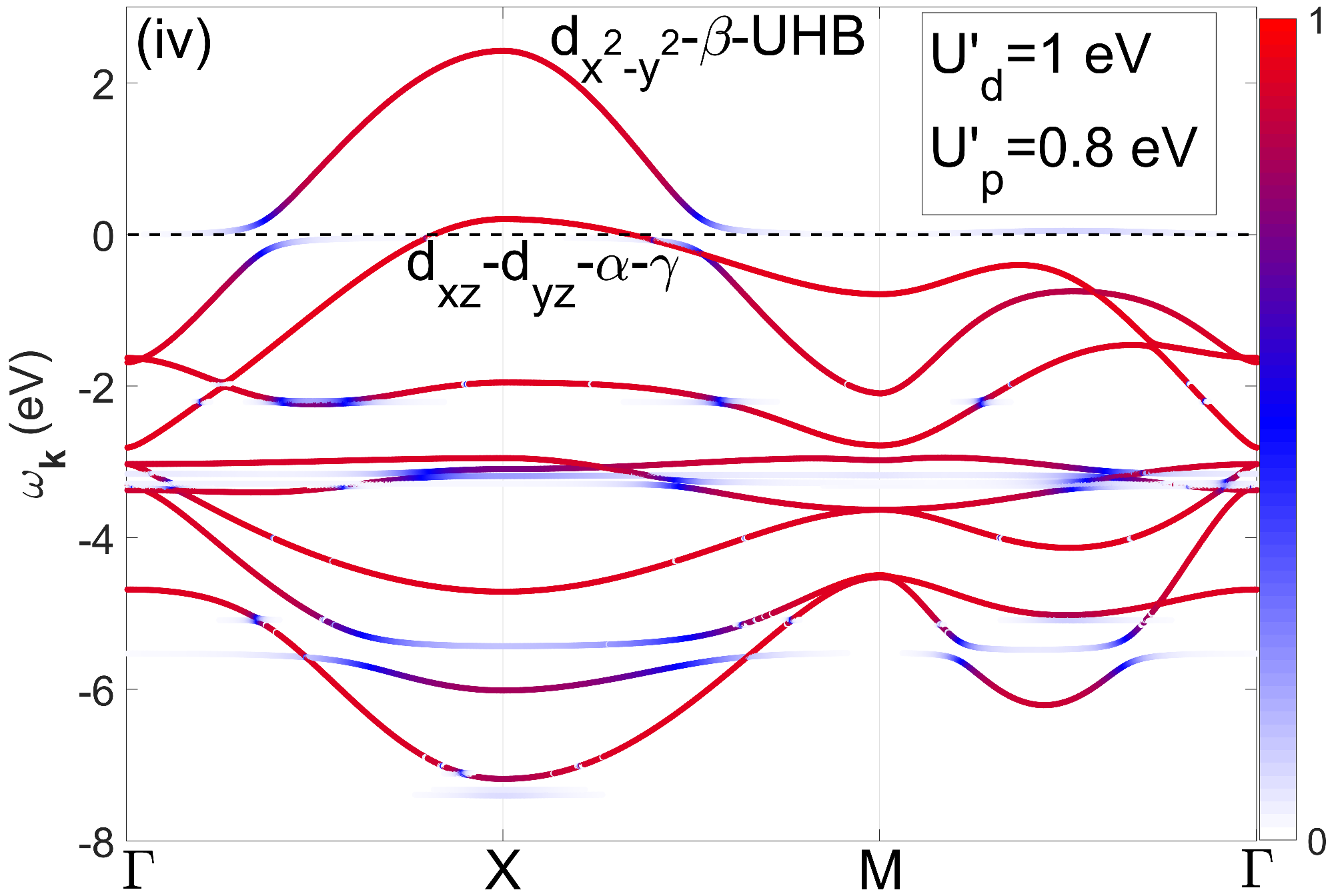}
\caption{\label{fig:bs} (Color online) The band structure of CuO monolayer for selected points in Fig.2a with the Coulomb parameters (i) $U'_d=2$ and $U'_p=0.5$, (ii) $U'_d=7$ and $U'_p=2$, (iii) $U'_d=5$ and $U'_p=3$, (iv) $U'_d=1$ and $U'_p=0.8$ eV.}
\end{figure*} 
\section{\label{sec:Ud_Up} The band structure, the magnitude and type of the band gap depending on the Coulomb parameters $U'_d$ and $U'_p$}
Typically, a diagram showing the type and magnitude of the band gap is constructed in the parameter space of on-site energy, hopping integral, and intra-orbital Coulomb interaction at the central transition metal atom. In a more realistic model, the excitation energies depend on different types of Coulomb interactions, as discussed in the previous section. The presence or absence of a band gap, its type, and the orbital nature of the states at the top of the valence band depend significantly on the values of ${U'_d}$ and ${U'_p}$, as well as their ratio. The surface representing the type and magnitude of the band gap in the ${U'_d}$ - ${U'_p}$ parameter space, for fixed values of hopping integrals and on-site energies obtained from \textit{ab initio} calculations~\cite{Makarov2025_J}, is shown in Figs.~\ref{fig:pd_Ud_Up}a and b, respectively.
In the system without Coulomb interactions, the Fermi level intersects the band formed by the ${d_{{x^2} - {y^2}}}$- and $\beta $-orbitals in the middle. Thus, at ${U'_d}={U'_p}=0$, the CuO monolayer is in a metallic state (Fig.~\ref{fig:pd_Ud_Up}). Due to the strong hybridization between the copper ${d_{{x^2} - {y^2}}}$- and oxygen $\beta $-orbitals, they contribute approximately equally to the spectral weight of this band. When the Coulomb interaction on copper, ${U'_d}$, is activated, this band splits into the LHB (${d_{{x^2} - {y^2}}}$-$\beta$-LHB) and UHB (${d_{{x^2} - {y^2}}}$-$\beta$-UHB), opening a finite indirect band gap, with the Fermi level falling into this gap (Fig.~\ref{fig:bs}, panel (i)). The band gap is of the Mott-Hubbard type, formed due to the excitations ${d_{{x^2} - {y^2} \downarrow {\bf{f}}}}{d_{{x^2} - {y^2} \uparrow {\bf{g}}}} \to {d_{{x^2} - {y^2} \downarrow {\bf{g}}}}{d_{{x^2} - {y^2} \uparrow {\bf{g}}}}$.
In the region of wave vectors ${\rm X} = \left( {\pi ,0} \right)$, $\left( {0,\pi } \right)$, $\left( {2\pi ,\pi } \right)$, $\left( {\pi ,2\pi } \right)$, the spectral weight of states in the ${d_{{x^2} - {y^2}}}$ - $\beta$-LHB band is close to zero. The ${d_{{x^2} - {y^2}}}$ - $\beta$-LHB acquires the nature of the oxygen $\gamma $-orbitals (light blue color near the point $U'_d=0.25$, $U'_p=0$ in Fig.~\ref{fig:pd_Ud_Up}b) in the ${\rm X}$-region due to hybridization with the ${d_{xz}} - {d_{yz}} - \alpha  - \gamma $ band. The excitations between the minima of the conductivity band at points $\Gamma  = \left( {0,0} \right)$, $\left( {2\pi ,2\pi } \right)$, $\left( {2\pi ,0} \right)$, $\left( {0,2\pi } \right)$, and the maxima of the valence band at the ${\rm X}$-points, exhibit charge transfer (Fig.~\ref{fig:pd_Ud_Up}a, purple region) between the copper ${d_{{x^2} - {y^2}}}$-orbital of the ${d_{{x^2} - {y^2}}}$-$\beta$-UHB (Fig.~\ref{fig:bs}, panels (i)–(iv)) and the oxygen $\gamma $-orbital (Fig.~\ref{fig:pd_Ud_Up}b, light blue region), which is mixed with the ${d_{{x^2} - {y^2}}}$-$\beta$-LHB.

The magnitude of the band gap increases with increasing ${U'_d}$, as do the energies of the ${d_{{x^2} - {y^2}}}$-$\beta$-LHB and ${d_{{x^2} - {y^2}}}$-$\beta$-UHB. As a result, the ${d_{{x^2} - {y^2}}}$-$\beta$-LHB separates from the ${d_{xz}}$ - ${d_{yz}}$ - $\alpha$ - $\gamma $ band (Fig.~\ref{fig:bs}, panel (i)). The influence of the latter on the orbital nature of the states at the ${\rm X}$ points weakens, and the states acquire the nature of the ${d_{{x^2} - {y^2}}}$ and $\beta $-orbitals, similar to the entire LHB band. In the red regions of Fig.~\ref{fig:pd_Ud_Up}a, the band gap is of the Mott-Hubbard type, and the top of the valence band is predominantly formed by the ${d_{{x^2} - {y^2}}}$-orbital (Fig.~\ref{fig:pd_Ud_Up}b, red region).

At ${U'_d} > 2.5$ eV, the rate of increase in the band gap magnitude changes. This occurs because the band of the ${d_{xy}}$-orbitals reaches the top of the valence band (Fig.~\ref{fig:bs}, (ii); green region in Fig.~\ref{fig:pd_Ud_Up}b). As a result, the type of band gap changes in this region: it becomes an interorbital gap (Fig.~\ref{fig:pd_Ud_Up}a, olive green region) between $d$-orbitals of different types. In the parameter region where the effects of ${U'_d}$ predominates over ${U'_p}$, this indirect gap opens between the ${d_{{x^2} - {y^2}}}$-orbitals of the ${d_{{x^2} - {y^2}}}$-$\beta$-UHB and the ${d_{xy}}$-orbital at the top of the valence band (Fig.~\ref{fig:bs}, panel (ii)). The energy of the oxygen $p$-bands increases with increasing ${U'_p}$, causing them to rise to the bands of the completely filled $d$-orbitals (${d_{xy}}$, ${d_{3{z^2} - {r^2}}}$, ${d_{xz}}$, ${d_{yz}}$). It results in an increase in the effects of $p-d$ hybridization. Since the ${d_{xz}}$, ${d_{yz}}$-orbitals overlap most strongly with the $p$-orbitals, the band of the ${d_{xz}}$, ${d_{yz}}$-orbitals acquires the largest width, and it is this band that reaches the top of the valence band (Fig.~\ref{fig:bs}, panel (iii); yellow region in Fig.~\ref{fig:pd_Ud_Up}b). The expulsion of the ${d_{xz}}$-${d_{yz}}$-$\alpha$-$\gamma$ band to the top of the valence band is accompanied by a decrease in the band gap. In this corresponding parameter region, the indirect band gap still has the same $d$-type interorbital gap (Fig.~\ref{fig:pd_Ud_Up}a, olive green region), but now it separates the excitations of the type ${d_{{x^2} - {y^2} \downarrow {\bf{f}}}}{d_{xz \uparrow {\bf{g}}}} \to {d_{{x^2} - {y^2} \downarrow {\bf{g}}}}{d_{{x^2} - {y^2} \uparrow {\bf{g}}}}$.

At even higher values of ${U'_p}$, the contribution of oxygen orbitals to the spectral weight of the states in the ${d_{xz}}$ - ${d_{yz}}$ - $\alpha$  - $\gamma $ band at the top of the valence band becomes dominant. As a result, the interorbital gap gradually transforms into a charge-transfer gap (Fig.~\ref{fig:pd_Ud_Up}a, purple region). The maximum contribution to the spectral weight at the top of the valence band initially comes from the oxygen $\alpha $-orbital (Fig.~\ref{fig:bs}, panel (iv)), and later from the $\gamma $-orbital (blue region in Fig.~\ref{fig:pd_Ud_Up}b) as ${U'_p}$ increases. The magnitude of the charge-transfer gap, $E_g$, decreases with increasing $U'_p$. At a certain ratio between ${U'_d}$ and ${U'_p}$, the $p$-bands rise to the ${d_{{x^2} - {y^2}}}$-$\beta$-UHB and close the band gap (white region in Fig.~\ref{fig:pd_Ud_Up}b, where $E_g=0$).

\begin{figure*}
\includegraphics[width=0.33\linewidth]{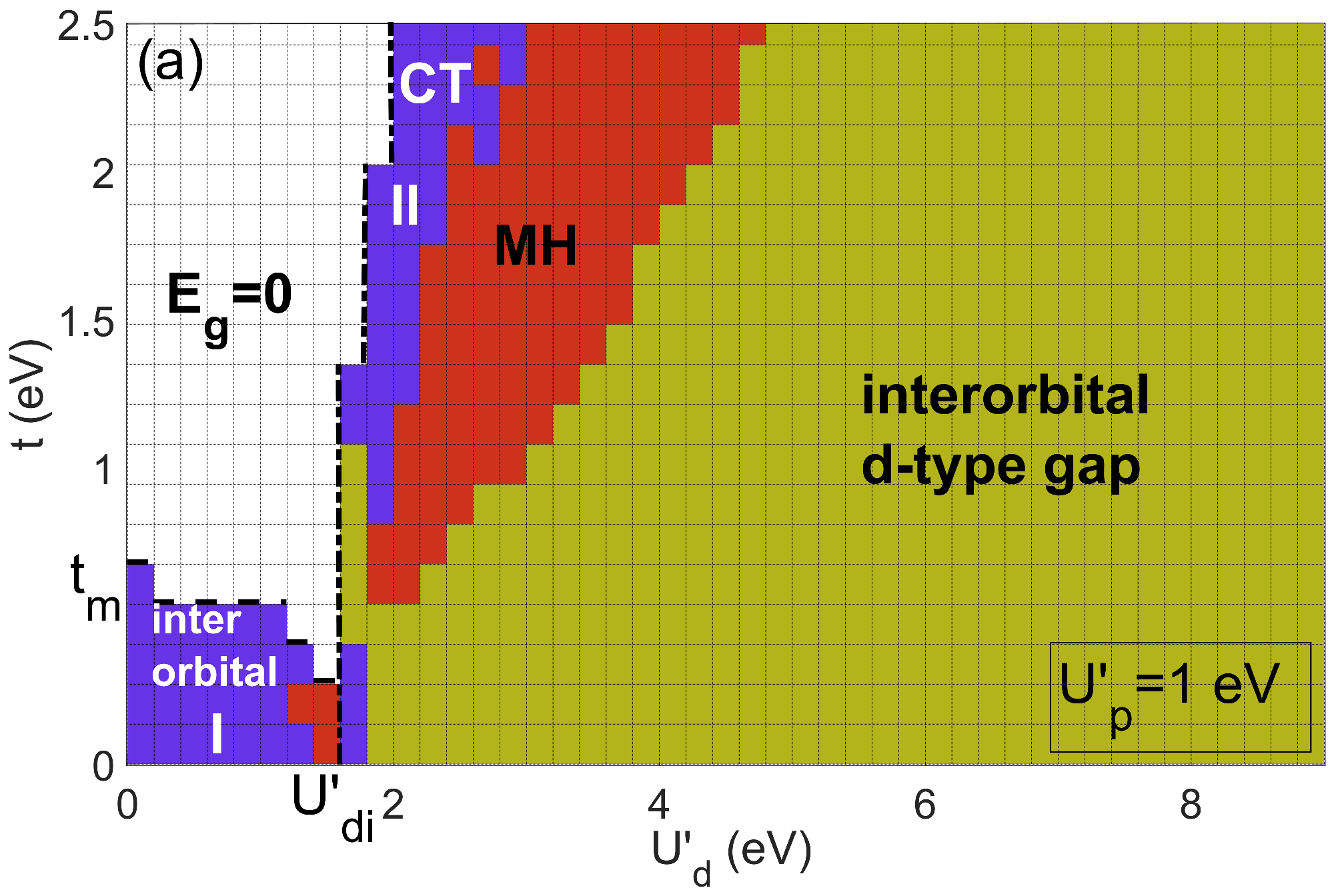}
\includegraphics[width=0.33\linewidth]{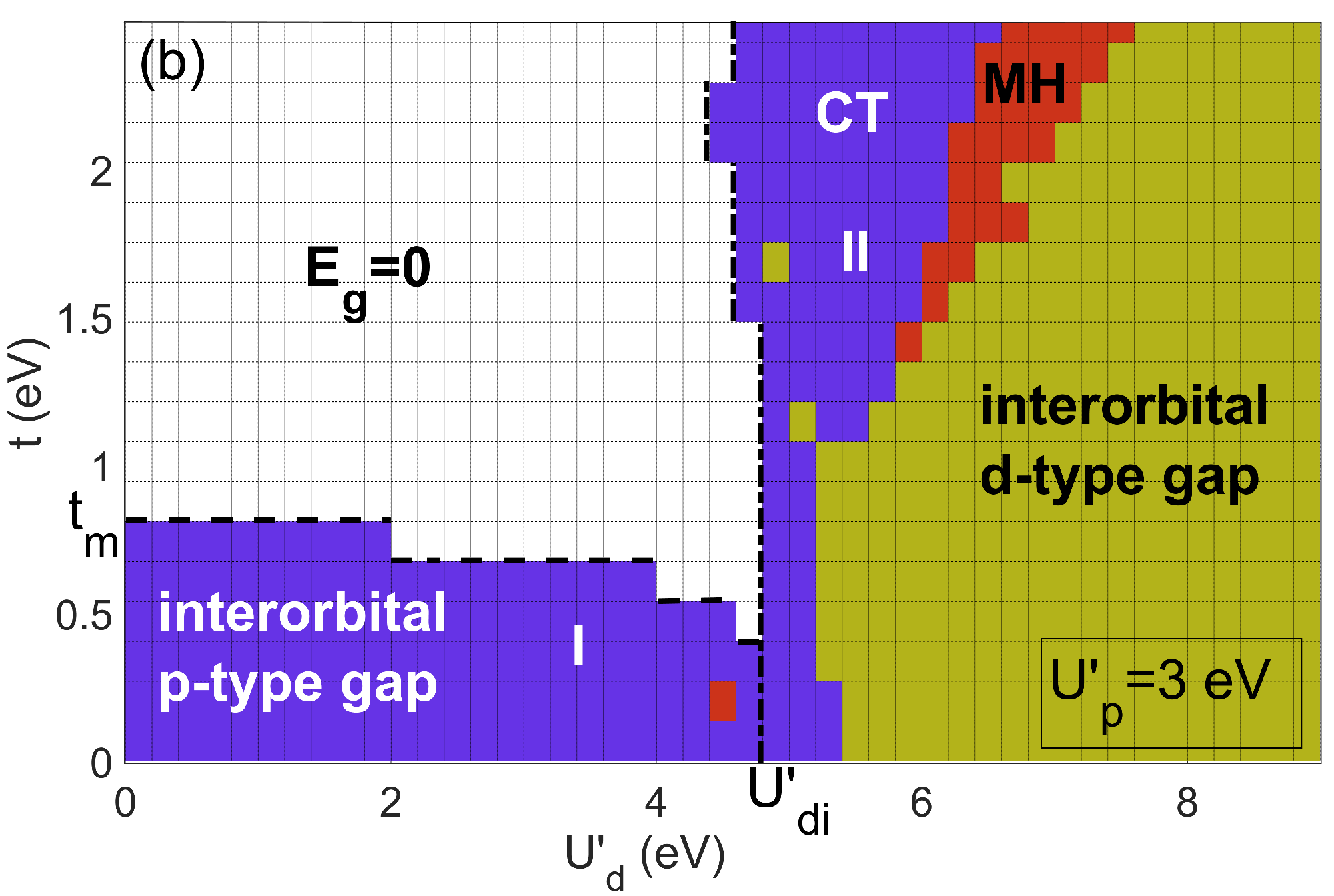}
\includegraphics[width=0.33\linewidth]{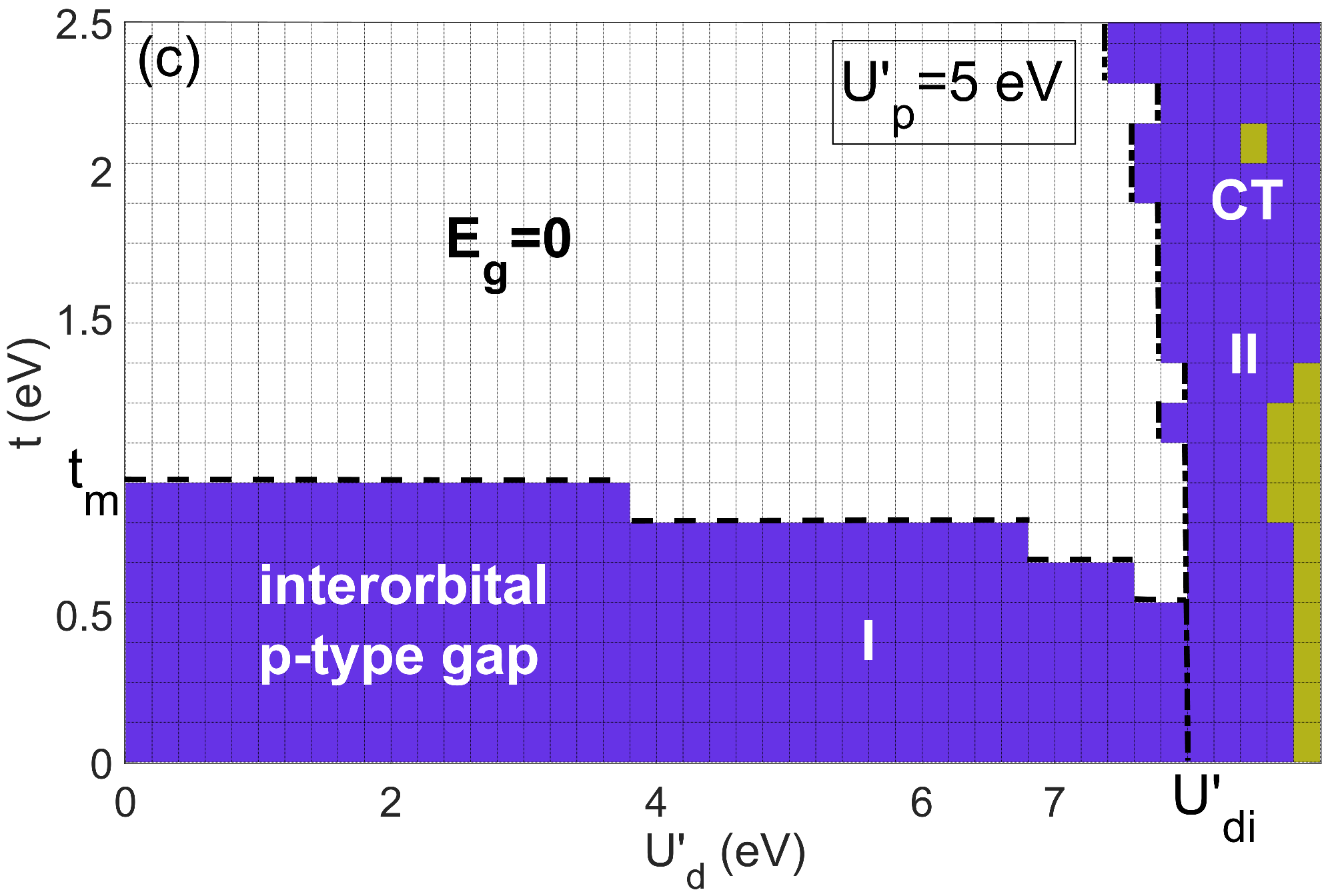}
\caption{\label{fig:tvsU_2D} (Color online) The maps of the band gap type in the space of Coulomb parameter $U'_d$ and hopping integral $t$ at (a) $U'_p=1$, (b) $U'_p=3$, (c) $U'_p=5$ eV.}
\end{figure*}

\begin{figure*}
\includegraphics[width=0.33\linewidth]{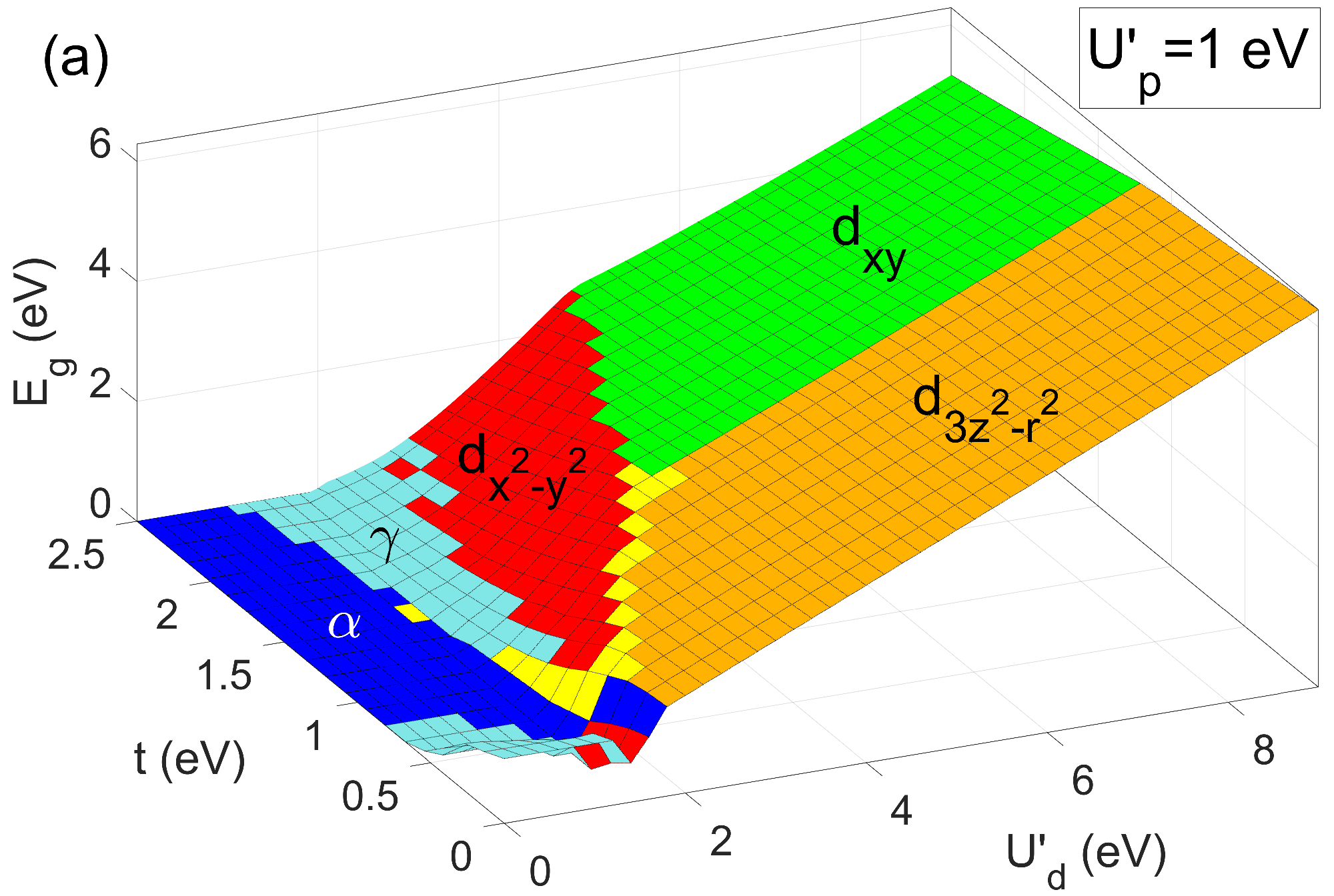}
\includegraphics[width=0.33\linewidth]{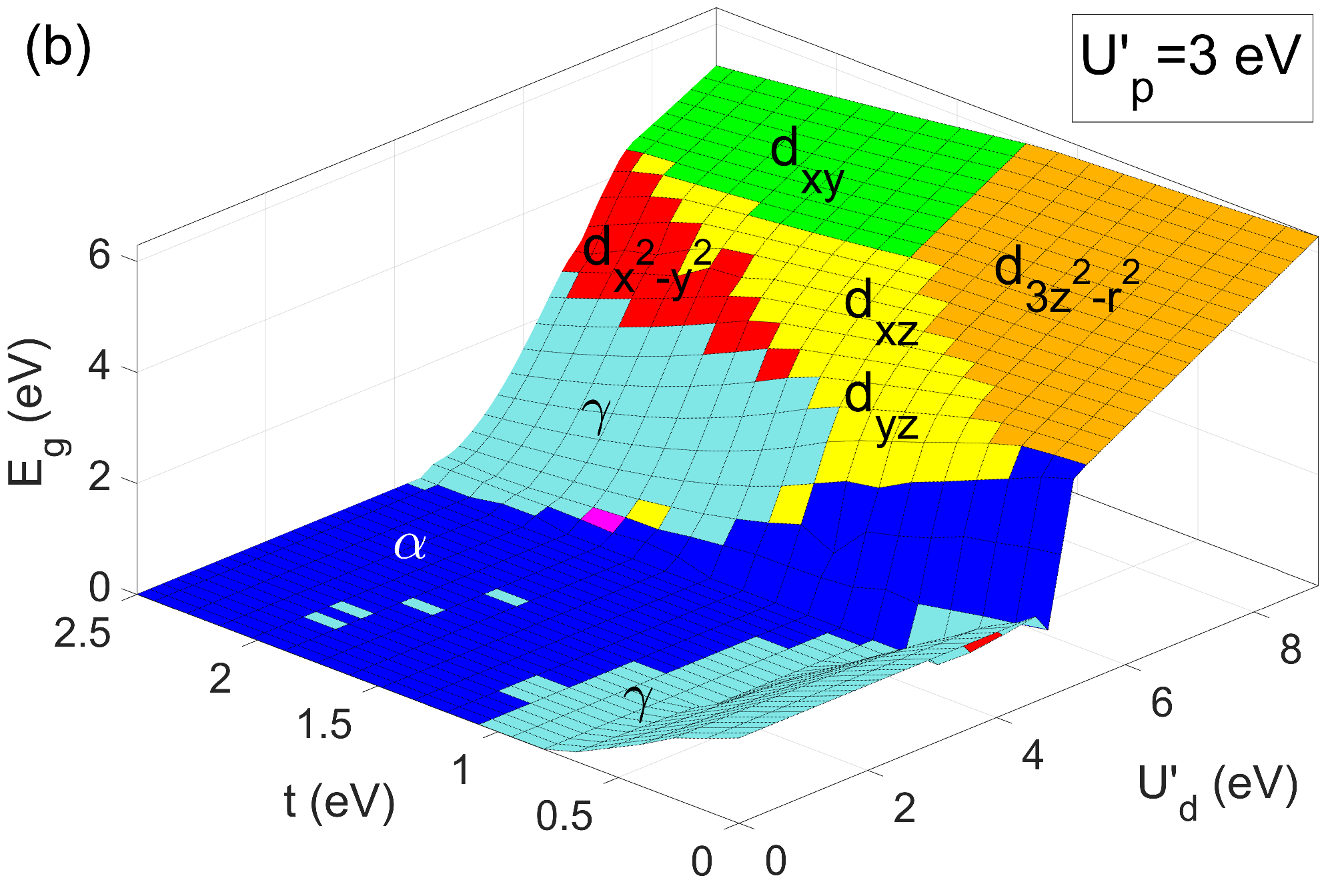}
\includegraphics[width=0.33\linewidth]{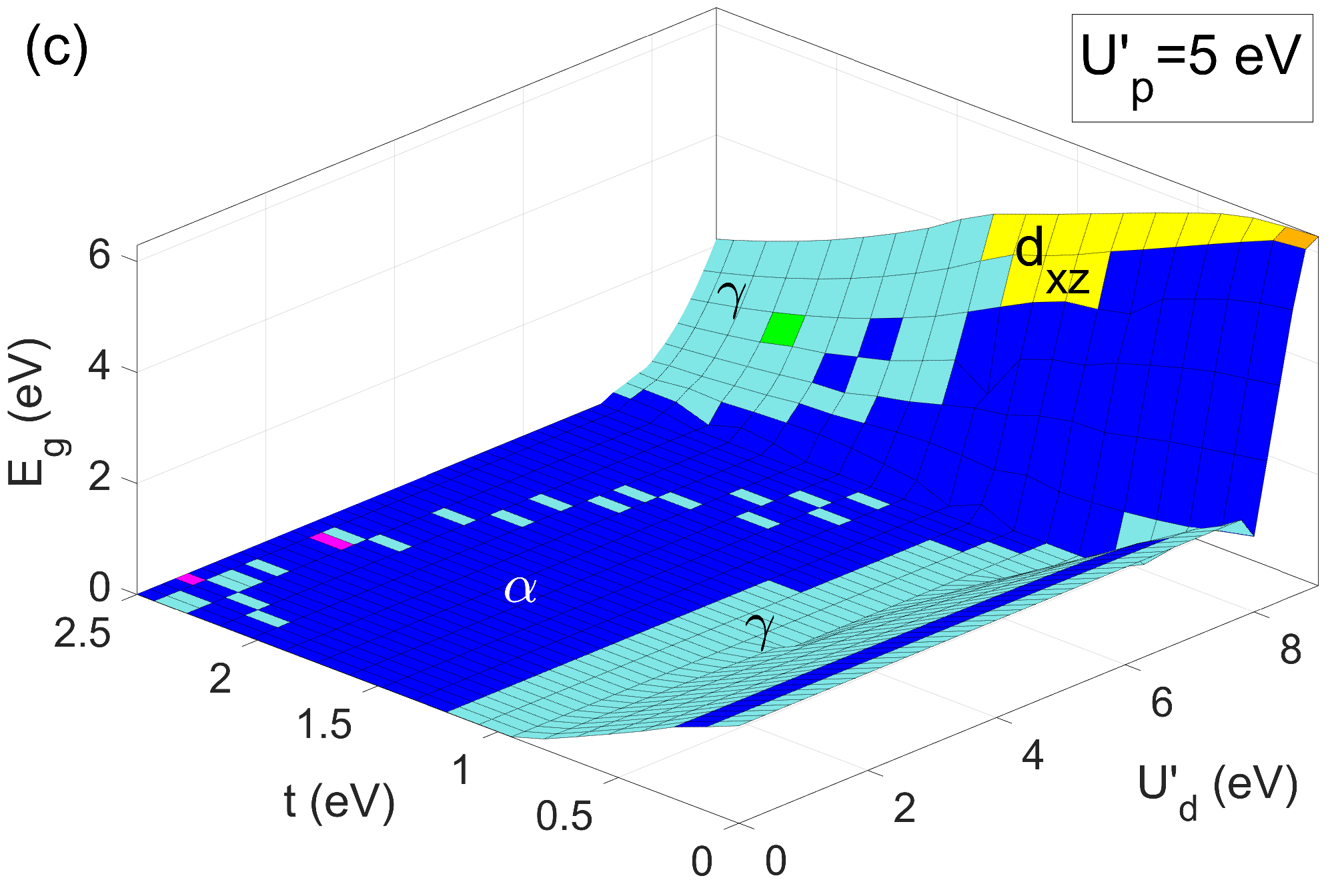}
\caption{\label{fig:tvsU_3D} (Color online) Surfaces of the band gap magnitude supplemented by an indication of the orbital nature of the states at the top of the valence band in the space of Coulomb parameter $U'_d$ and hopping integral $t$ at (a) $U'_p=1$, (b) $U'_p=3$, (c) $U'_p=5$ eV.}
\end{figure*}

\begin{figure*}
\includegraphics[width=0.5\linewidth]{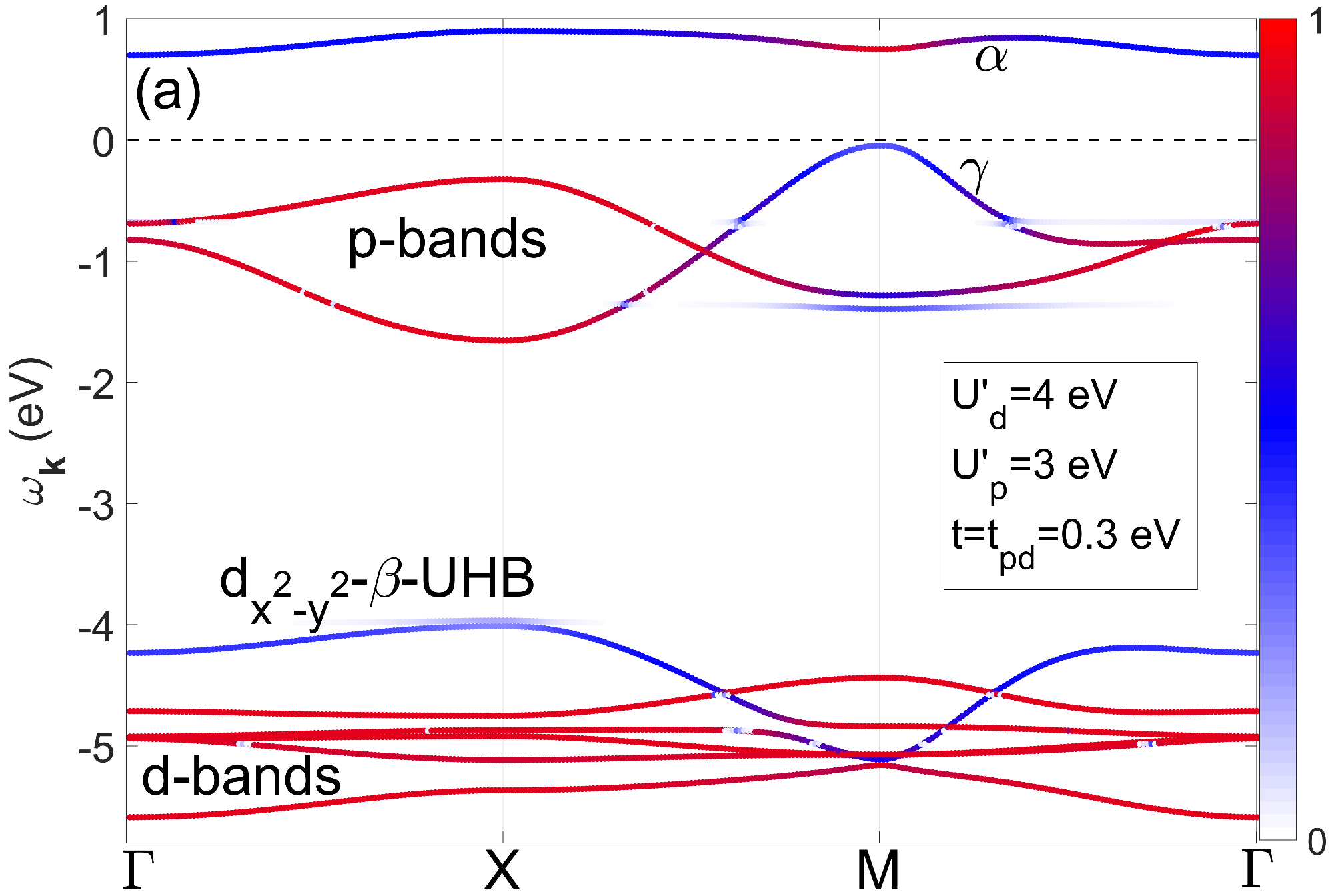}
\includegraphics[width=0.5\linewidth]{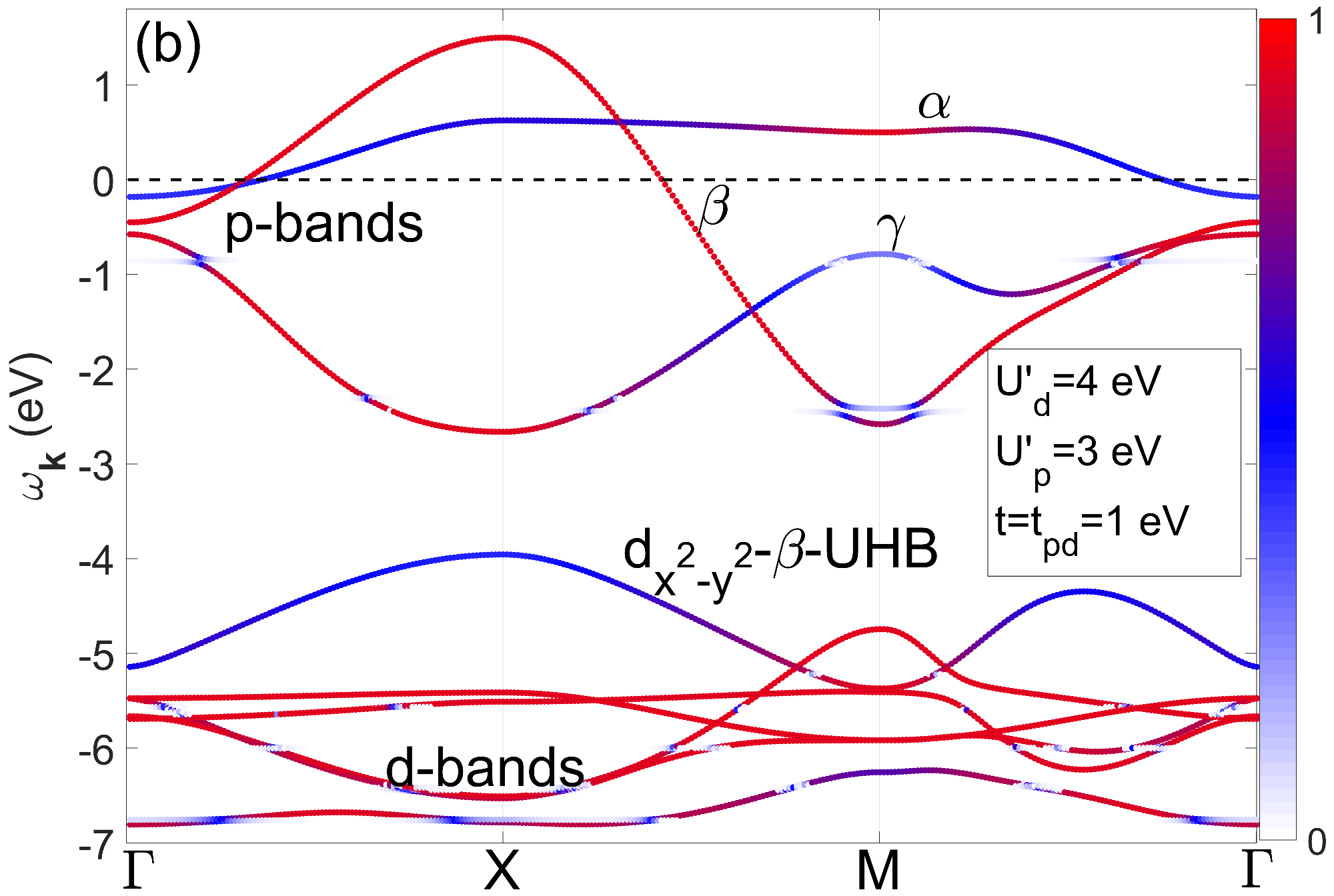}
\caption{\label{fig:bs_kt} (Color online) (a) The band structure of CuO monolayer at Coulomb parameters (a) $U'_d=4$ and $U'_p=3$, $t=0.3$ (b) $U'_d=4$ and $U'_p=3$, $t=1$ eV.}
\end{figure*}
\section{\label{sec:Ud_t} The type of the band gap depending on the Coulomb parameter $U'_d$ and hopping integral $t$ at fixed $U'_p$}
Another parameter, besides $U'_d$ and $U'_p$, that influences whether the CuO monolayer will be in a metallic or insulating state is the magnitude of hybridization between orbitals. There are many different types of hopping integrals between all orbitals in the eight-band $p-d$ model used in this work~\cite{Makarov2025_J,Makarov2025_P}. To simplify the analysis, we will consider only one effective parameter, $t$, that directly controls the value of the largest hopping integral, ${t\left({d_{{x^2} - {y^2}},p_x}\right)}$ (and ${t\left({d_{{x^2} - {y^2}},p_y}\right)}$), between the copper $d_{x^2-y^2}$ and the nearest oxygen $p_x$ (and $p_y$) orbitals. The remaining hopping integrals also change, but their initial ratio with ${t\left({d_{{x^2} - {y^2}},p_x}\right)}$, as obtained from the \textit{ab initio} calculations~\cite{Makarov2025_J,Makarov2025_P}, is preserved. We construct a map of the band gap type in the parameter space of "hopping integral $t$" vs. "Coulomb interaction on copper ${U'_d}$" at fixed values of ${U'_p}$ (Fig.~\ref{fig:tvsU_2D}a-c). The white region in these maps indicates the area where the band gap is zero (Fig.~\ref{fig:tvsU_2D}a-c). The size of this zero-band-gap region depends on $U'_p$: the larger $U'_p$, the larger the area of this region. The band gap can close only if the top of the valence band is formed by oxygen $p$-states (purple regions in Fig.~\ref{fig:tvsU_2D}a-c; light blue regions in Fig.~\ref{fig:tvsU_3D}a-c). The $p$-bands can be moved to the top of the valence band only if the ratio ${{{U'_p}} \mathord{\left/
 {\vphantom {{{U'_p}} {{U'_d}}}} \right.
 \kern-\nulldelimiterspace} {{U'_d}}}$ is sufficiently large. The widening of the bands sufficient to close the band gap occurs only for the bands with a significant contribution of the oxygen $p$-orbitals to their spectral weight.

The first region (region I) with a non-zero band gap is located in the range of small values of ${U'_d}$, specifically where the effects of ${U'_p}$ predominate over the effects of ${U'_d}$, and it extends from $t=0$ to the threshold value $t_m$ (Fig.~\ref{fig:tvsU_2D}a-c). In the region I, the conductivity band and the top of the valence band are formed by the $p$-bands $\alpha$- and $\gamma$, respectively (Fig.~\ref{fig:bs_kt}a). An interorbital gap opens between the oxygen $\alpha$- and $\gamma$-orbital bands (purple region I in Fig.~\ref{fig:tvsU_2D}a-c).
At $t=0$ and ${U'_p}>{U'_d}$, the band gap between the dispersionless $p$-bands is determined by the difference between the on-site hole energies $\nu _{0}^{\left( \alpha \right)}$ and $\nu _{0}^{\left( \gamma \right)}$ (expressions for these are given in~\cite{Makarov2025_J,Makarov2025_P}) for the $\alpha$- and $\gamma$-orbitals. An increase in $t$ leads to enhanced $p-d$ and $p-p$ hybridization, causing the width of the $\alpha$-, $\gamma$-, $\beta$-bands to increase. Since the hopping integral between the $d_{x^2-y^2}$- and $\beta$-orbitals is larger than the hopping integrals between the $p$-orbitals, the $\beta$-band experiences a more significant widening (Fig.~\ref{fig:bs_kt}b). The $\beta$-band closes the interorbital gap between the $p$-orbitals at $t=t_m$ (dashed line in Fig.~\ref{fig:tvsU_2D}a-c).

At $t>t_m$, the boundary between the region with $E_g=0$ and region II with a finite band gap is a nearly straight line at the value $U'_{di}$ (dot-dashed line in Fig.~\ref{fig:tvsU_2D}a-c). The effects of Coulomb interactions on copper start to dominate over the effects of $U'_p$ at this threshold value $U'_{di}$. The value of $U'_{di}$ increases with increasing $U'_p$. Specifically, $U'_{di}\approx 1.5$ eV at $U'_p=1$, $U'_{di}\approx4.8$ eV at $U'_p=3$ eV, and $U'_{di}\approx8$ eV at $U'_p=5$ eV. In other words, a metallic state can occur if ${{{{U'}_{di}}} \mathord{\left/
 {\vphantom {{{{U'}_{di}}} {{{U'}_p}}}} \right.
 \kern-\nulldelimiterspace} {{{U'}_p}}}<1.5-1.6$.
As $U'_d$ increases, the energy of the $d$-bands rises compared to the energy of the $p$-bands. When the energy of the $d_{x^2-y^2}$-UHB becomes larger than the energy of the $p$-bands, a band gap opens (purple region II in Fig.~\ref{fig:tvsU_2D}a-c). At slightly larger values of $U'_d$ than $U'_{di}$, the band gap takes on a charge-transfer character (purple region II in Fig.~\ref{fig:tvsU_2D}a-c).
With further increasing $U'_d$, the energy of the $d_{x^2-y^2}$-LHB and other $d$-bands also increases. As a result, these bands rise to the top of the valence band, and the band gap acquires either the Mott-Hubbard or the interorbital $d$-gap character (red and olive-green regions in Fig.~\ref{fig:tvsU_2D}a-c). In the region where $U'_d$ significantly dominates over $U'_p$ (olive-green region in Fig.~\ref{fig:tvsU_2D}a-c), the copper $d$-orbitals have the highest energies in the valence band.
Fig.~\ref{fig:tvsU_3D}a-c shows that in these regions, the $d_{3z^2-r^2}$ and $d_{xy}$ orbitals form the top of the valence band. At $t = 0$, hybridization effects are minimal, so the $d_{3z^2-r^2}$ orbital has the highest energy (Fig.~\ref{fig:tvsU_3D}a). This was evident from the structure of local hole states in~\cite{Makarov2025_J}. While the $d_{x^2-y^2}$ orbital has the largest on-site energy, the $d_{x^2-y^2}$-LHB lies lower in energy due to the absence of contributions from the intra-orbital Coulomb interaction ${U_d}$ (Fig.~\ref{fig:levels}a). Therefore, the $d_{3z^2-r^2}$-band becomes the highest among the bands of fully occupied $d$-orbitals.

\section{\label{sec:conclusion} Conclusion}
The electronic structure of local states and quasiparticle excitations in the crystal lattice of the CuO monolayer is studied for different values of the hopping integral $t$ between copper and oxygen and Coulomb parameters on copper (${U'_d}$) and oxygen (${U'_p}$). The energies of the zero-, single-, and two-hole eigenstates of the CuO cluster depend not only on the on-site energies and hopping integrals but also on the Coulomb interactions. The large magnitude of Coulomb interactions in systems with SEC and the large number of interacting electrons result in the contribution of Coulomb parameters to the energy of cluster eigenstates being greater than that of the on-site energies and hopping integrals.
Due to the large scales of the Coulomb parameters, the multiparticle cluster eigenstates and the dispersionless excitations between them are divided into separate blocks of states and excitations, depending on their orbital composition. As a result, the electronic structure can be considered as a set of four blocks: the LHB and UHB of quasiparticles formed by the half-filled copper $d_{x^2-y^2}$- and oxygen $\beta$-orbitals, the $d$-bands of the fully occupied ${d_{xy}}$-, $d_{3z^2-r^2}$-, ${d_{xz}}$-, ${d_{yz}}$-orbitals, and the oxygen $p$-bands.
If ${U'_d}$ is much larger than ${U'_p}$, the system is in an insulating state, and the band gap is the interband gap opened between the $d_{x^2-y^2}$-$\beta$-UHB and one of the fully occupied $d$-bands, which forms the top of the valence band. In this regime, the $p$-bands are located deep within the valence band and do not affect the states at the top of the valence band.
If the effects of the Coulomb parameters ${U'_d}$ and ${U'_p}$ approximately compensate each other, the band gap has either Mott-Hubbard or charge-transfer character. When the effect of ${U'_d}$ is slightly stronger than that of ${U'_p}$, the $d_{x^2-y^2}$-$\beta$-LHB has the highest energy in the valence band, leading to the Mott-Hubbard band gap. In the opposite case, when ${U'_p}$ slightly dominates over ${U'_d}$, the top of the valence band is formed by the molecular oxygen $\alpha$ or $\gamma$-orbitals, and the charge-transfer gap appears.
If ${U'_p}$ is much larger than ${U'_d}$, the CuO monolayer is in the metallic state. The first condition for the realization of the metallic state is $U'_d \lesssim 1.5 U'_p$. This condition is unlikely to be satisfied. However, even if it is satisfied, there is a second condition requiring that the magnitude of the hopping integrals between the copper and oxygen orbitals be greater than a certain value $t_m$, determined by ${U'_d}$ and ${U'_p}$.
The influence of the hybridization parameter $t$ on the electronic structure is mainly realized through a change in the largest hopping integral $t_{pd}$ between the copper $d_{x^2-y^2}$- and oxygen $\beta$-orbitals. This leads to an increase in the width of the oxygen $\beta$-band and the closing of the band gap between the other oxygen $p$-bands.
\section*{Acknowledgments}
The study was supported by the grant of the Russian Science Foundation № 25-22-20043, https://rscf.ru/project/25-22-20043/, the grant of the Krasnoyarsk Regional Fund of Science.


%
%

\bibliographystyle{spphys}       

\bibliography{refers_CuO}
%
%

\end{document}